\documentclass[11pt]{article}

\usepackage[a4paper,margin=2.5cm]{geometry}
\usepackage{graphicx}
\graphicspath{{figures/}}
\usepackage{booktabs}
\usepackage{amsmath}
\usepackage{url}
\usepackage{lineno}
\usepackage{authblk}
\usepackage[super,sort&compress]{natbib}
\usepackage{xr}
\title{Disentangling endogenous and exogenous drivers of landslide clustering}
\author{Vincenzo Citro$^{1,2}$, Jiancang Zhuang$^3$, Giuseppe Petrillo$^4$}
\affil{$^1$ Department of Industrial Engineering, University of Salerno, Fisciano 84084, Italy \\
$^2$ CNR-Nanotec, Rome Unit, P. le A. Moro 5, 00185 Rome, Italy \\
$^3$ Institute of Statistical Mathematics, Tokyo, Japan \\
$^4$ CNRS, ENS de Lyon, LPENSL, UMR5672, 69342, Lyon cedex 07, France}
\date{}

\begin{document}

\maketitle

\begin{abstract}
Clustering is ubiquitous in complex event systems, yet 
disentangling internally generated dependence from externally driven activity remains a fundamental challenge. Self-exciting point-process models are widely used to characterize endogenous dependence, but when external drivers are incompletely represented, externally driven clustering can be misattributed to event-to-event interactions. Here, we investigate this endogenous–exogenous (endo–exo) attribution problem in landslide catalogs, where rainfall provides an independently observed external driver. We develop ETAS-R, a self-exciting point-process framework that jointly accounts for environmental forcing, event-linked dependence and reporting variability. Applied to landslide catalogs across multiple regions, ETAS-R substantially reduces the inferred endogenous component relative to conventional self-exciting formulations, revealing that much of the apparent event-to-event dependence is associated with unresolved environmental forcing and observation processes. Explicitly representing rainfall also improves predictive performance, with ETAS-R consistently outperforming the landslide hazard models and benchmark point-process formulations considered here. These results show that the inferred balance between endogenous and exogenous activity depends critically on how external forcing and observation processes are represented, and establish a general framework for separating internal propagation from externally driven activity in complex event systems.
\end{abstract}

% ======================= INTRODUCTION =======================
% =========================================================================
% INTRODUCTION (~800 words, 4 paragraphs, no subheadings)
% =========================================================================

\section*{Introduction}

How much of a system's activity is generated within the system, and how much is driven from outside? This endogenous--exogenous (``endo--exo'') attribution problem recurs in any system in which events can trigger further events. Self-exciting point processes, introduced by Hawkes \cite{hawkes1971spectra} and developed in seismology as the epidemic-type aftershock sequence (ETAS) model \cite{ogata1988statistical,ogata1998spacetime}, formalize it: the conditional intensity decomposes into a background rate plus contributions triggered by past events, and the branching ratio, i.e. the expected number of directly triggered offspring per event, measures the endogenous share of activity \cite{helmstetter2002subcritical,filimonov2012quantifying}. The framework now underpins inference on aftershocks, financial reflexivity, near-repeat crime and epidemic transmission \cite{bacry2015hawkes,mohler2011selfexciting,meyer2014powerlaw,reinhart2018review}. Yet it carries a well-documented structural weakness: when the background is held stationary while the true exogenous forcing varies in time, the likelihood can explain the resulting clustering only through the triggering term, and the branching ratio inflates. Seismology met this bias in fluid-driven swarms and induced seismicity \cite{hainzl2005detecting,kumazawa2014nonstationary,llenos2013modeling, petrillo2024fluids} and in catalog incompleteness \cite{sornette2005apparent}; finance met it in nonstationary market activity, where apparent near-criticality largely dissolves once the exogenous baseline is modeled \cite{filimonov2015apparent,omi2017hawkes,wheatley2019endoexo}. Covariate-forced backgrounds remain a
recognized open frontier of the field \cite{reinhart2018review,reinhart2018selfexciting}, and unmodeled variation in reporting biases the endogenous component as well \cite{bracher2021marginal}.

Rainfall-triggered landslides provide an unusual empirical test of the endo--exo attribution problem because their dominant external driver is measured independently of the event catalog. Satellite precipitation products can therefore be incorporated directly into the background intensity to test whether inferred self-excitation changes as the measured description of external forcing improves. This comparison is difficult in markets, crime or epidemics, where external drivers are often latent or only indirectly observed. Landslide forecasting has progressed from empirical rainfall intensity--duration thresholds \cite{caine1980rainfall,guzzetti2008rainfall,segoni2018review} to NASA's Landslide Hazard Assessment for Situational Awareness systems (the heuristic LHASA v1 \cite{kirschbaum2018satellite} and machine-learned LHASA v2 \cite{stanley2021datadriven,khan2022global}) and to deep-learning forecasts of shallow-landslide populations \cite{mondini2023deep}. These approaches estimate hazard from environmental covariates but contain no explicit event-linked component. They therefore cannot quantify how much observed clustering is associated with shared weather and how much remains linked to previous events.

Evidence for clustering in landslide catalogs is abundant, but its origin has not been quantitatively separated within a likelihood-based framework. Landslide time series are over-dispersed relative to a Poisson process \cite{witt2010temporal}, while multi-temporal inventories show that previous failures can alter local susceptibility over extended spatial and temporal scales \cite{samia2017landslides,samia2020dynamic}. Elevated landslide rates may also persist for months to years after earthquakes \cite{marc2015transient,tanyas2021closer,leshchinsky2021enhanced}. Benz and Blum found that about 40\% of GLC events occur in clusters associated with a common storm \cite{benz2019global}, highlighting the role of precipitation, which is itself temporally clustered \cite{banfi2024temporal}.

Previous point-process models have mainly used Cox-type formulations, where latent fields account for excess clustering \cite{lombardo2018point,lombardo2020space,bryce2025updated,yadav2023joint}. Such models do not include an explicit triggering kernel or branching parameter and thus cannot quantify event-linked dependence. This distinction is particularly important for the GLC, whose media-based reporting rate also varies through secular trends, weekly cycles and bursts of attention \cite{kirschbaum2010global,kirschbaum2015spatial,petley2012global,froude2018global,dandridge2023spatial}. A model that jointly accounts for environmental forcing, event-linked dependence and reporting variability is therefore needed. Here we develop such a model, a covariate-forced self-exciting point process that separates these three components within a single likelihood, and apply it to 6,009 GLC events across the conterminous United States (CONUS), South Asia and the Philippines. To our knowledge, this is the first direct empirical test of endo–exo misattribution in a natural-hazard catalog using an independently measured external driver. Incorporating satellite rainfall, terrain and reporting covariates reduces the inferred branching parameter by 65--80\% across regions, showing that most apparent self-excitation reflects omitted forcing or observation structure. Rainfall alone also predicts held-out events better than a covariate-free self-exciting model, and in CONUS and South Asia apparent self-excitation decreases further when CHIRPS rainfall is replaced by IMERG. The improved attribution translates into substantially sharper retrospective hazard ranking: within the top-ranked 1\% of cell-days, the full model captures 54--62\% of held-out landslides across regions, compared with 15--28\% for reproduced LHASA v2. A statistically supported event-linked component remains but cannot be uniquely assigned to physical landslide-to-landslide triggering. Together, these results show that most self-excitation inferred from landslide catalogs is associated with omitted forcing or reporting structure and establish a practical route toward more focused landslide situational awareness.

% ======================= RESULTS =======================
\section*{Results}
% ===== RESULTS, part 1 (R1-R4) =====
% Fragment only: no preamble, no \begin{document}.

\subsection*{Rainfall and reporting generate strongly clustered landslide catalogs}

We analyzed 6,009 events from NASA's Global Landslide Catalog (GLC) that survive cleaning in three study regions: 3,311 in the conterminous United States (CONUS), 2,019 in South Asia and 679 in the Philippines \cite{kirschbaum2010global,kirschbaum2015spatial,froude2018global}. Three properties of these catalogs define the attribution problem addressed here (Fig.~\ref{fig:eda}).

First, landslides are strongly clustered in space and time. Within 7 days and 50~km, CONUS contains 4,196 event pairs compared with approximately 860 under a randomized null, a 4.9-fold excess. The corresponding excesses are 3.7-fold in South Asia (1,616 versus ${\sim}442$ pairs) and 4.2-fold in the Philippines (608 versus ${\sim}146$ pairs). Considered alone, these patterns are compatible with event-to-event triggering, but they are also expected when multiple landslides respond to the same storm \cite{witt2010temporal,samia2017landslides,benz2019global}.

Second, the independently measured external forcing is at least as concentrated as the events. Landslide occurrence in the highest daily-rainfall bin is 153, 80.9 and 50.3 times the corresponding regional base rate in CONUS, South Asia and the Philippines, respectively. When rainfall is expressed relative to local climatology, the highest 7-day accumulation bin reaches a 474-fold increase in CONUS. Because storms are themselves temporally clustered, landslides can inherit strong space--time dependence from the atmosphere without one landslide causing another \cite{banfi2024temporal}.

Third, the observation process varies substantially through time. The GLC is assembled primarily from media reports, and its reporting biases are well documented \cite{kirschbaum2010global,petley2012global,dandridge2023spatial}. The reported event rate during the final three catalog years is 6.02 times that during the first three years in CONUS and 3.03 times in South Asia, whereas it decreases to 0.82 in the Philippines. Approximately 44\% of timestamps occur at exactly midnight, consistent with day-resolution reporting rather than precisely measured occurrence times.

Raw clustering therefore cannot distinguish endogenous propagation from shared rainfall forcing and correlated reporting. All three processes can generate an excess of nearby events. Their contributions must instead be estimated within a common likelihood in which they compete to explain the same observations.

\subsection*{A unified likelihood separates forcing, event-linked dependence and reporting}

We modelled each region as a self-exciting point process on a daily grid of active land cells. The conditional intensity in cell $c$ on day $t$ is

\begin{equation}
\Lambda(c,t) \;=\; \nu(t)\,\Bigl[\,\mu_0\,\mu(c)\,e^{\boldsymbol{\beta}^{\top}\mathbf{x}(c,t)} \;+\; K \sum_{i:\,1\le t-t_i\le 30} \kappa(m_i)\, g(t-t_i)\, f(c_i\!\to\! c)\Bigr].
\label{eq:etasr}
\end{equation}

The first term represents externally forced occurrence: $\mu_0$ is a global scale, $\mu(c)$ is the long-run susceptibility of cell $c$ (normalized to unit mean and estimated by expectation--maximization \cite{zhuang2002stochastic,veen2008estimation}), and $e^{\boldsymbol{\beta}^{\top}\mathbf{x}(c,t)}$ describes its modulation by the vector $\mathbf{x}(c,t)$ of standardized rainfall and terrain covariates of cell $c$ on day $t$ (Methods). The second term represents residual dependence associated with previously cataloged landslides. The mark-productivity multiplier $\kappa(m_i)$, a function of the size class $m_i$ of event $i$, is normalized to have mean one over the events used to fit the model. Because $g$ and $f$ are normalized temporal and spatial kernels \cite{hawkes1971spectra,helmstetter2002subcritical}, $K$ is the baseline branching parameter under unit reporting intensity: event $i$ has $K\kappa(m_i)$ expected direct offspring, and averaging over the fitted-event mark distribution gives $K E[\kappa(m_i)]=K$. 
Triggered intensity begins on the day after an event, so same-day co-occurrence is not classified as event-to-event triggering. The factor $\nu(t)$ represents relative temporal variation in reporting intensity and multiplies both components. Because this factor also modifies the realized number of reported offspring, we report $K$, the reporting-normalized quantity $K_{\mathrm{eff}}$ defined in Methods, and the triggered share of fitted total intensity.

We compared seven model variants: homogeneous Poisson, static background, rain only, covariate-free ETAS, ETAS-R, ETAS-R with terrain and the complete ETAS-R model including reporting-attention covariates. All models were trained on events before 1 January 2015 and evaluated on the withheld period from January 2015 to September 2017, containing 1,300 events in CONUS, 734 in South Asia and 131 in the Philippines (Table~\ref{tab:ablation}).

The complete model attains the highest held-out log likelihood in every region: $-9404.25$ in CONUS, $-5409.63$ in South Asia and $-987.30$ in the Philippines. A control containing seasonal harmonics but no measured rainfall leaves $K$ almost unchanged in CONUS and the Philippines and explains only part of its reduction in South Asia (Supplementary Table~6). The reduction in apparent self-excitation therefore requires measured rainfall and cannot be reproduced by deterministic seasonality alone. Estimation checks, train--test separation, alternative rainfall timing and optimization diagnostics are reported in Methods.

\subsection*{Measured forcing removes most apparent self-excitation}

Across all three regions, incorporating measured forcing and reporting variation removes most of the self-excitation inferred by the covariate-free model. The baseline branching parameter $K$ decreases from $K=0.1542$ (95\% confidence interval 0.1127--0.2108) to $0.0534$ (0.0383--0.0743) in CONUS, from $0.3334$ (0.2538--0.4379) to $0.0669$ (0.0470--0.0954) in South Asia and from $0.2196$ (0.1424--0.3387) to $0.0716$ (0.0413--0.1242) in the Philippines (Fig.~\ref{fig:k}a). These changes correspond to reductions of 65\%, 80\% and 67\%, respectively. Because $\kappa(m_i)$ is normalized to have mean one, $K$ is the mean baseline branching ratio under unit reporting intensity, $\nu(t)=1$. The two models nevertheless estimate different reporting trajectories, so we also compared them using the scale-invariant, reporting-normalized quantity $K_{\mathrm{eff}}$ defined in Methods. On this scale, the reductions are 66\%, 75\% and 71\% (Supplementary Table 9).

The same conclusion holds on the fitted-intensity scale. The share of total intensity associated with previous events decreases from 0.64 to 0.28 in CONUS, from 0.61 to 0.24 in South Asia and from 0.24 to 0.11 in the Philippines (Table~\ref{tab:ablation}). Thus, adjustment for measured forcing and reporting removes 53--61\% of the event-linked contribution inferred by the covariate-free model.

Most of the reduction occurs when rainfall first enters the background. Moving from covariate-free ETAS to ETAS-R reduces $K$ by factors of 2.49, 3.83 and 1.81 in CONUS, South Asia and the Philippines, respectively. Adding terrain and reporting-attention covariates produces further reductions of 1.16-, 1.30- and 1.69-fold. The result is therefore not attributable solely to the additional reporting terms.

Most importantly, the rain-only model, which contains no self-exciting component, predicts held-out events better than covariate-free ETAS in every region. Its test log likelihood improves from $-10232.5$ to $-9879.2$ in CONUS, from $-5882.6$ to $-5744.5$ in South Asia and from $-1118.6$ to $-1036.2$ in the Philippines. Its AUC is also higher in all three regions: 0.9554 versus 0.9446, 0.9609 versus 0.9478 and 0.8827 versus 0.8027, respectively. Observing the external driver therefore provides more predictive information than the substantial event-to-event dependence inferred when that driver is omitted.

These results show that a large branching parameter in a covariate-free landslide model cannot be interpreted directly as evidence of endogenous propagation. When a storm generates multiple nearby landslides, unresolved forcing is assigned to the self-exciting component, inflating the apparent contribution of previous events.

\subsection*{Improved rainfall measurements further reduce apparent endogeneity}

The attribution changes further when only the measurement of the external driver is improved. In CONUS, $K$ decreases from 0.154 with no rainfall covariates to 0.081 with CHIRPS rainfall and 0.062 with IMERG rainfall (Fig.~\ref{fig:k}b). It then decreases to 0.059 after adding terrain and to 0.053 in the complete model. The event-linked kernel is specified identically across these comparisons; the principal change is the information supplied to the exogenous background.

The same product-dependent reduction occurs in South Asia, where replacing CHIRPS with IMERG decreases $K$ from 0.1437 to 0.0871. It is not reproduced in the Philippines, where the corresponding estimate increases from 0.1123 to 0.1211. The profile-likelihood intervals of the two Philippine estimates overlap almost completely, however, and the difference is not distinguishable from sampling variation. We therefore restrict the evidence for an additional CHIRPS-to-IMERG reduction to CONUS and South Asia.

The primary result does not depend on the rainfall product. At the ETAS-R level, CHIRPS produces $K=0.0814$, $0.1437$ and $0.1123$, compared with covariate-free values of $0.1542$, $0.3334$ and $0.2196$. Thus, even the coarser rainfall product removes approximately half or more of the apparent self-excitation in each region. Because the CHIRPS analysis was run only through the ETAS-R specification, it replicates the rainfall-associated reduction independently but does not provide a complete second model sequence.

The reduction is also stable across time in the Philippines, the smallest catalog. It occurs in all four disjoint two-year periods, with reduction factors of 4.40, 2.15, 4.30 and 3.98 (median 4.14; Fig.~\ref{fig:k}c). Together, the alternative rainfall product and temporal analyses show that the central reduction is not produced by a single satellite product or one restricted catalog interval.

A second estimator, which does not assume an Omori law for the temporal kernel, gives almost the same reduction. Stochastic reconstruction \cite{zhuang2002stochastic} attributes each event probabilistically either to the background or to a single earlier event, and estimates the temporal kernel separately at each daily lag (Methods). Refitting the covariate-free and complete models in this way yields reduction factors of 2.80, 4.96 and 3.06 in CONUS, South Asia and the Philippines, compared with 2.89, 4.98 and 3.07 from direct maximization of the likelihood (Supplementary Table 9). Within the direct estimator, running twenty updates of the susceptibility field $\mu(c)$ instead of the default three lowers the CONUS factor to 2.72 (Methods).

% ===== Table 1: full IMERG ablation =====

\begin{table}[t]
\centering
\caption{\textbf{Model comparison with IMERG forcing.} All models were trained on data before 1 January 2015 and evaluated on the withheld 1 January 2015 to September 2017 test window (1,300 / 734 / 131 events in CONUS, South Asia and the Philippines). Columns: number of free parameters of the numerical maximization (the EM-estimated susceptibility field $\mu(c)$ contributes additional, uncounted effective degrees of freedom, so AIC is comparable across rows sharing that field but understates absolute model complexity); Akaike information criterion (AIC) on the training window; out-of-sample log-likelihood on the test window; information gain (IG, nats per event; zero for the homogeneous Poisson reference); area under the receiver-operating-characteristic curve (AUC); Molchan-diagram area skill score (ASS, computed exactly; see Methods); the self-excitation (branching) parameter $K$; and the triggered share, the fraction of the fitted intensity contributed by the triggering term (invariant to the $\nu(t)$ scaling). Dashes denote models without a triggering term. ASS is undefined for a constant-intensity model (all cell-days tie at a single threshold) and is shown as ---. The CHIRPS-forced ETAS-R estimates of $K$ are reported in the text.}
\label{tab:ablation}
\footnotesize
\setlength{\tabcolsep}{3.5pt}
\begin{tabular}{lrrrrrrrr}
\toprule
Model & Par. & AIC (train) & $\log L$ (test) & IG & AUC & ASS & $K$ & Trig.\ share \\
\midrule
\multicolumn{9}{l}{\textit{CONUS}} \\
Homogeneous Poisson   & 1 & 44686.0 & $-13833.8$ & 0.0000 & 0.5000 & --- & --- & --- \\
Static background     & 1 & 36042.6 & $-11553.8$ & 1.7539 & 0.9213 & 0.8382 & --- & --- \\
Rain only             & 26 & 29857.0 & $-9879.2$ & 3.0421 & 0.9554 & 0.9108 & --- & --- \\
Classic ETAS          & 20 & 32161.5 & $-10232.5$ & 2.7703 & 0.9446 & 0.8888 & 0.1542 & 0.6405 \\
ETAS-R                & 32 & 28829.9 & $-9486.2$ & 3.3443 & 0.9616 & 0.9232 & 0.0618 & 0.2987 \\
ETAS-R + terrain      & 37 & 28617.4 & $-9430.3$ & 3.3873 & 0.9646 & 0.9293 & 0.0586 & 0.2937 \\
ETAS-R full           & 39 & 28504.6 & $-9404.3$ & 3.4074 & 0.9650 & 0.9300 & 0.0534 & 0.2796 \\
\midrule
\multicolumn{9}{l}{\textit{South Asia}} \\
Homogeneous Poisson   & 1 & 28113.2 & $-7736.2$ & 0.0000 & 0.5000 & --- & --- & --- \\
Static background     & 1 & 23251.0 & $-6491.8$ & 1.6954 & 0.9272 & 0.8505 & --- & --- \\
Rain only             & 26 & 19563.1 & $-5744.5$ & 2.7135 & 0.9609 & 0.9217 & --- & --- \\
Classic ETAS          & 20 & 21456.9 & $-5882.6$ & 2.5253 & 0.9478 & 0.8950 & 0.3334 & 0.6120 \\
ETAS-R                & 32 & 19233.2 & $-5519.1$ & 3.0206 & 0.9648 & 0.9296 & 0.0871 & 0.2547 \\
ETAS-R + terrain      & 37 & 18942.7 & $-5462.7$ & 3.0974 & 0.9685 & 0.9369 & 0.0781 & 0.2324 \\
ETAS-R full           & 39 & 18914.2 & $-5409.6$ & 3.1697 & 0.9694 & 0.9388 & 0.0669 & 0.2402 \\
\midrule
\multicolumn{9}{l}{\textit{Philippines}} \\
Homogeneous Poisson   & 1 & 10158.4 & $-1271.2$ & 0.0000 & 0.5000 & --- & --- & --- \\
Static background     & 1 & 9486.3 & $-1190.3$ & 0.6183 & 0.7849 & 0.5659 & --- & --- \\
Rain only             & 26 & 7791.4 & $-1036.2$ & 1.7941 & 0.8827 & 0.7653 & --- & --- \\
Classic ETAS          & 20 & 8936.3 & $-1118.6$ & 1.1654 & 0.8027 & 0.6050 & 0.2196 & 0.2404 \\
ETAS-R                & 32 & 7621.2 & $-1013.3$ & 1.9692 & 0.8860 & 0.7720 & 0.1211 & 0.1497 \\
ETAS-R + terrain      & 37 & 7443.3 & $-992.5$ & 2.1282 & 0.8901 & 0.7801 & 0.1008 & 0.1237 \\
ETAS-R full           & 39 & 7431.2 & $-987.3$ & 2.1675 & 0.8904 & 0.7807 & 0.0716 & 0.1126 \\
\bottomrule
\end{tabular}
\end{table}

% ----- Figure 1 -----
\begin{figure}[t]
\centering
\IfFileExists{figures/fig1.pdf}{\includegraphics[width=\textwidth]{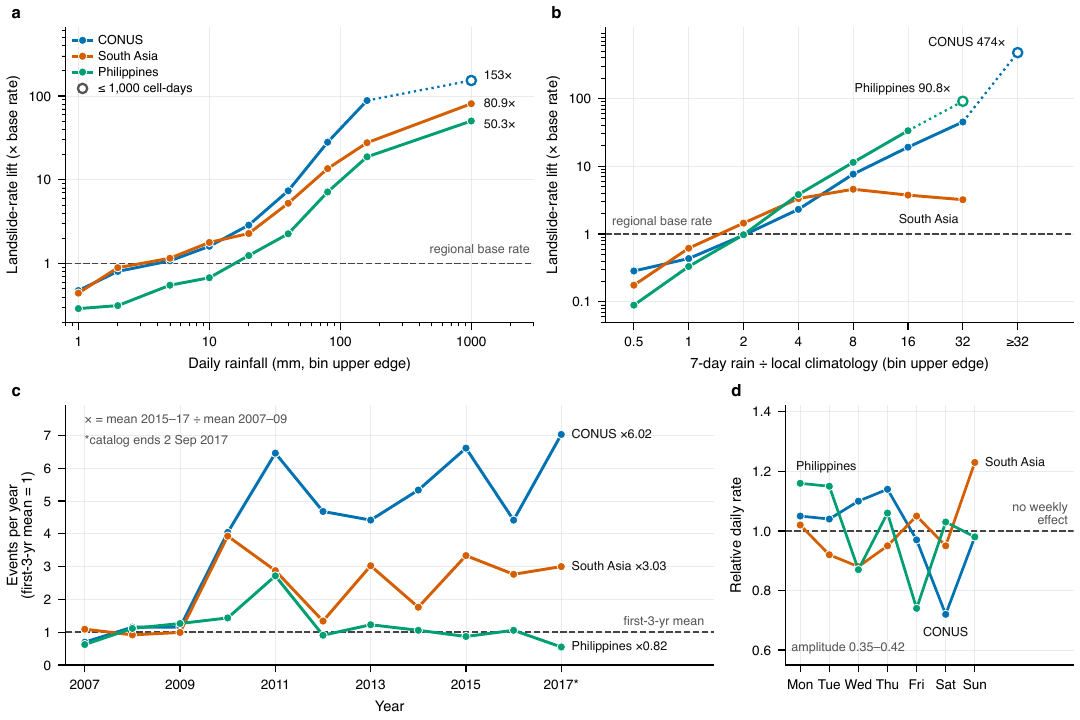}}{\fbox{[Figure 1: figures/fig1.pdf not found]}}
\caption{\textbf{Rainfall forcing and reporting biases in the landslide catalog.}
All panels use the cleaned NASA Global Landslide Catalog (GLC; $n = 6{,}009$ events,
2007--2017: conterminous United States (CONUS) 3,311, South Asia 2,019, Philippines 679)
with rainfall from CHIRPS (Climate Hazards group InfraRed Precipitation with Station data).
\textbf{a}, Landslide-rate lift, i.e. the event rate in a rainfall bin divided by the regional
mean rate (dashed line, regional base rate), as a function of same-day rainfall (bin upper
edge; log--log axes) for CONUS (blue), South Asia (vermilion) and the Philippines (green).
Filled symbols mark bins with more than 1,000 cell-days of exposure; open symbols (dotted
connectors) mark sparse bins with at most 1,000 cell-days. In the wettest bin (160--1,000~mm)
the landslide rate is amplified up to 153-fold (CONUS; 3 events in 394 cell-days), 80.9-fold
(South Asia) and 50.3-fold (Philippines).
\textbf{b}, As in \textbf{a}, but for 7-day antecedent rainfall expressed as a multiple of
the local climatological 7-day mean. The open-ended top bin ($\geq$32 times climatology,
plotted at the axis end) reaches a 474-fold lift in CONUS (10 events in 423 cell-days); the
Philippines reach 90.8-fold in the 16--32 bin (2 events in 93 cell-days).
\textbf{c}, Reporting drift: events per year in each region, normalized to that region's mean
over the first three catalog years (2007--2009; dashed line). End labels give the ratio of
the 2015--2017 mean to the 2007--2009 mean: $\times$6.02 (CONUS), $\times$3.03 (South Asia),
$\times$0.82 (Philippines). The asterisk marks 2017 as a partial year (study window ends
30 September 2017).
\textbf{d}, Relative reporting rate by day of week (Monday--Sunday; dashed line at 1 = no
weekly effect). The peak-to-trough amplitude is 0.42 (CONUS), 0.35 (South Asia) and 0.42
(Philippines). Landslide occurrence has no physical weekly forcing, and the weekly modulation of rainfall in the same data is small and out of phase with that of the reports (Methods). The 35--42\% weekly modulation of reported events is therefore attributed to reporting practices. Together with the secular drift in \textbf{c}, this motivates the inclusion of explicit reporting-intensity terms in the model.}
\label{fig:eda}
\end{figure}

% ----- Figure 2 -----
\begin{figure}[t]
\centering
\IfFileExists{figures/fig2.pdf}{\includegraphics[width=\textwidth]{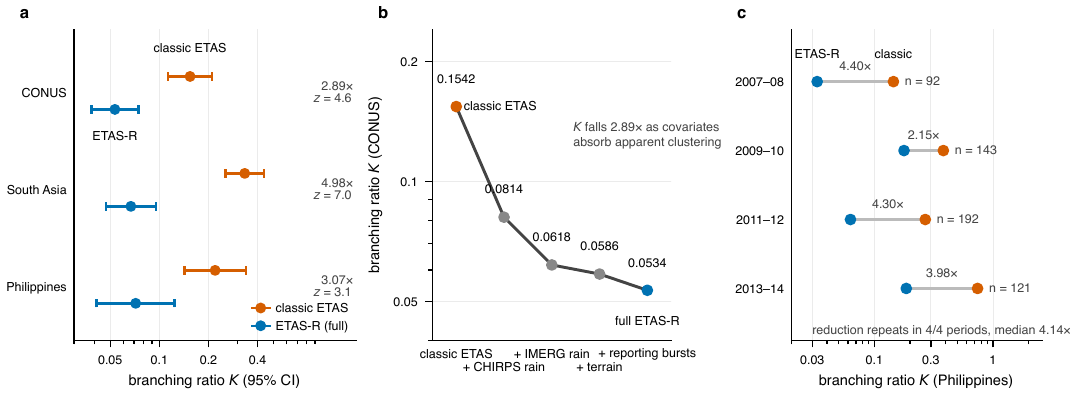}}{\fbox{[Figure 2: figures/fig2.pdf not found]}}
\caption{\textbf{A covariate-free ETAS model overestimates landslide self-excitation
three- to five-fold.} Throughout, the temporal and spatial triggering kernels are normalized to unit sum, and the mark-productivity multiplier $\kappa(m_i)$ is normalized to have mean one over the events used to fit the model. Therefore, $K$ is the baseline branching parameter and equals the mean branching ratio under unit reporting intensity, $\nu(t)=1$, and event $i$ has $K\kappa(m_i)$ expected direct offspring (Methods).
\textbf{a}, Branching ratio $K$ (point estimate and 95\% confidence interval, CI, from the
standard error of $\log K$; log scale) for the classic epidemic-type aftershock sequence
model (ETAS, vermilion), which is covariate-free --- its background is stationary except for
the annual and weekly reporting terms shared by all models --- and for the full
rainfall-driven model (ETAS-R, blue), whose background is further modulated by rainfall,
terrain and media-attention covariates, in the three study regions: the conterminous United States (CONUS),
$K = 0.1542$ $[0.1127, 0.2108]$ versus $0.0534$ $[0.0383, 0.0743]$; South Asia, $0.3334$
$[0.2538, 0.4379]$ versus $0.0669$ $[0.0470, 0.0954]$; and the Philippines, $0.2196$
$[0.1424, 0.3387]$ versus $0.0716$ $[0.0413, 0.1242]$. The reduction factors are
2.89$\times$ (95\% CI of the ratio $[1.83, 4.56]$, $z = 4.6$), 4.98$\times$ ($[3.19, 7.79]$,
$z = 7.0$) and 3.07$\times$ ($[1.52, 6.18]$, $z = 3.1$), where $z$ is the standard score of
the log-ratio ($|z| > 1.96$ indicates significance at the 5\% level). On the reporting-normalized scale $K_{\mathrm{eff}}$ (Methods), which is comparable between models with different reporting terms, the reductions are 2.91$\times$, 3.95$\times$ and 3.44$\times$ (Supplementary Table 9).
\textbf{b}, CONUS ablation staircase: $K$ falls monotonically as physical and reporting
covariates are added or improved to the classic model ($K = 0.1542$) --- rainfall from the Climate Hazards Group
InfraRed Precipitation with Station data (CHIRPS; $K = 0.0814$), rainfall from the Integrated
Multi-satellitE Retrievals for the Global Precipitation Measurement mission (IMERG;
$K = 0.0618$), terrain covariates ($K = 0.0586$) and media-attention (reporting-burst) covariates
($K = 0.0534$, the full ETAS-R model) --- a 2.89$\times$ total reduction: apparent
self-excitation is progressively absorbed by the exogenous drivers.
\textbf{c}, Stability of the reduction across disjoint two-year sub-periods in the
Philippines (2007--2014; $n$ is the number of catalogued landslides per window): classic ETAS
versus ETAS-R give $K = 0.145$ versus $0.033$ in 2007--2008 (4.40$\times$, $n = 92$),
$0.382$ versus $0.178$ in 2009--2010 (2.15$\times$, $n = 143$), $0.269$ versus $0.063$ in
2011--2012 (4.30$\times$, $n = 192$) and $0.742$ versus $0.186$ in 2013--2014 (3.98$\times$,
$n = 121$); the reduction repeats in 4/4 periods (median factor 4.14$\times$).}
\label{fig:k}
\end{figure}

% =========================================================================
% RESULTS part 2: subsections R5-R8 (fragment; no preamble)
% =========================================================================

\subsection*{Residual event-linked dependence remains after covariate adjustment}

Correcting the attribution does not abolish self-excitation. In the full model the branching parameter is $K = 0.0534$ (95\% confidence interval 0.0383--0.0743) in CONUS, $K = 0.0669$ (0.0470--0.0954) in South Asia and $K = 0.0716$ (0.0413--0.1242) in the Philippines (Fig.~\ref{fig:k}, with fitted kernel parameters in Table~\ref{tab:kernel}). These intervals quantify the precision of the estimates, but they cannot by themselves establish that triggering is present: with $K$ constrained positive, the interval on $\log K$ excludes zero by construction, and because the kernel-shape parameters are unidentified when $K = 0$, a likelihood-ratio test against a $\chi^2$ reference is also invalid (Methods). 
The evidence for $K > 0$ is nevertheless strong. Compared with the same model using identical covariates but without the triggering term, the full model yields likelihood-ratio statistics of 900.3 in CONUS, 245.8 in South Asia, and 101.3 in the Philippines. We further calibrated the statistic using a parametric bootstrap in the Philippines, where the evidence is weakest. Across 79 catalogs simulated under the fitted no-trigger model, all kernel parameters were re-estimated for each replicate. The resulting $p$-value was 0.0125, the smallest value possible with 79 replicates. The largest likelihood-ratio statistic under the null was 10.6, roughly an order of magnitude smaller than the smallest value observed in the data. These results provide strong evidence for a residual event-linked component, even after accounting for the measured covariates.
%The likelihood evidence for $K > 0$ is nevertheless strong: against the same model with identical covariates but the triggering term removed, the full model attains likelihood-ratio statistics of 900.3 (CONUS), 245.8 (South Asia) and 101.3 (Philippines); the parametric-bootstrap calibration of this statistic---79 catalogs simulated under the fitted no-trigger model, with all kernel parameters re-estimated on each replicate, run in the Philippines, the region with the weakest evidence---is $p = 0.0125$, the minimum attainable with 79 replicates: the largest null statistic is 10.6, an order of magnitude below the smallest observed value. 
Its fitted contribution to total intensity is 0.28, 0.24 and 0.11 in CONUS, South Asia and the Philippines, respectively, but this statistical component cannot be assigned uniquely to physical landslide-to-landslide triggering. The fitted kernel is short-range in time---it links events at 1--30-day lags---but not sharply bounded in space: the full-model scale parameters are $d_0 = 17$, 22 and 5~km (Table~\ref{tab:kernel}), yet in the Philippines the decay exponent $q$ sits at its lower optimizer bound, so the heavy spatial tail is cut only by the 150-km truncation. In terms of kernel mass, the median triggering distance of the full model falls within the source $0.25^{\circ}$ cell in South Asia and the Philippines and at 22~km in CONUS, while the 90th percentile reaches 55, 37 and 55~km---a tenth of the mass extends to several times $d_0$. 

The hillslope-scale path dependence reported by Samia and colleagues—elevated susceptibility within about 60~m of previous failures, persisting over years to decades \cite{samia2017landslides,samia2020dynamic,chen2024recurrent,temme2020future}—occurs on spatial and temporal scales that are outside the support of our kernel. The same is true of the multi-year transient weakening reported after earthquakes \cite{marc2015transient,tanyas2021closer,leshchinsky2021enhanced}. These studies therefore address different scales from ours, and our results neither confirm nor rule out their findings.
At the scales captured by our kernel, moreover, physical triggering is not the only process that could produce the observed pattern. Sub-cell storm structure that is unresolved by the gridded forcing, repeated reports of the same failure over several days, or continued local media attention following a widely publicized event could all produce short-lag, near-cell clustering similar to that expected from triggering. These mechanisms cannot be distinguished from physical triggering using these data alone.
We can, however, test one of these alternatives directly. Collapsing all catalog entries occurring within 3 days and 10~km of an earlier event removes 14.6\%, 12.3\%, and 16.5\% of events in CONUS, South Asia, and the Philippines, respectively. The resulting residual is essentially unchanged in CONUS ($K = 0.050$ versus 0.053) and South Asia (0.059 versus 0.067), but decreases by more than half in the Philippines (0.030 versus 0.072). This suggests that the residual in the two larger regions is not primarily a consequence of duplicate reporting. In the Philippines the collapse is ambiguous, because it removes genuine short-range triggering together with duplicates and cannot tell how much of the reduction is due to each (Supplementary Table~6).

The temporal kernel estimated by stochastic reconstruction (Methods) provides a second test, which we calibrated on catalogs simulated on the Philippine grid (Supplementary Note~3). At this grid spacing, triggered events in these catalogs fall mostly in the source cell, as duplicates do, so the concentration of the residual in the source cell is not, in itself, evidence of duplicate reporting. Timing can separate the two, because re-reports filed within a few days of a failure would concentrate the kernel in its first three lags. When 15\% of the events of catalogs simulated without triggering are reported again one to three days later in the same cell, the reconstructed kernel places 0.92--0.97 of its mass at lags 1--3, whereas the observed catalog gives 0.44; the Philippine residual is therefore not dominated by short-delay re-reports. The statistic also responds to smaller shares: re-reporting 2\% of the events of catalogs simulated with branching at the fitted $K$ raises the mass from 0.35--0.47 to 0.54--0.59. Because those catalogs are generated from the kernel reconstructed on the observed catalog, however, this establishes the sensitivity of the test rather than an independent bound on the share of re-reports, and re-reports at longer delays escape the test altogether.

The residual is also robust to the events with an unknown trigger label, which account for 34\%, 8\%, and 2\% of the three regional catalogs. Excluding these events and refitting the models gives classic-model $K$ values of 0.1484, 0.3353, and 0.2047, and full-model values of 0.0567, 0.0705, and 0.0658, respectively. Thus, the reduction in $K$ is essentially unchanged in all three regions (Supplementary Table~7).
We therefore interpret the residual $K$ as an approximate upper bound on contagion at $1$--$30$-day lags. The bound is approximate because missing forcing can inflate $K$, whereas a spatially uniform attention term could absorb some genuine triggering. We quantify both effects with a simulation-recovery experiment using the Philippine configuration (Supplementary Table~6). In eight catalogs simulated from the fitted model with true $K = 0.072$, the covariate-free model recovers $K = 0.233$ on average (range 0.168--0.321), corresponding to roughly a three-fold inflation. The full model instead recovers $K = 0.076$ (0.048--0.110), close to the true value. Conversely, in four forcing-only catalogs with $K = 0$, the covariate-free model produces a spurious $K = 0.158$ on average, whereas the full model gives 0.003. Within this simulation design, therefore, the full model neither generates triggering when none is present nor systematically removes genuine triggering through the attention terms.
As a further check, we add the attention terms to the classic model while leaving out all rainfall covariates. This isolates the effect of reporting-related flexibility. The resulting $K$ falls to 0.117, 0.114, and 0.117 across the three regions. In South Asia, this accounts for most of the reduction from 0.333, but the estimates remain well above the full-model values of 0.053--0.072 in all three regions. Thus, measured rainfall contributes additional explanatory power beyond what can be captured by reporting-related attention terms alone.

Finally, we tested whether event-to-event dependence acting below the $0.25^{\circ}$ cell could be hidden by the grid (Supplementary Note~4). The test is made possible by two public datasets: the GLC records a location accuracy for every event, so that 951 cleaned events in western Washington and Oregon are located to within 1~km, and Daymet provides daily rainfall on a 1-km grid for North America\cite{daymet2022}. We first simulated catalogs with triggering at 0.5--2~km and refitted them on the $0.25^{\circ}$ grid. The injected branching parameter is recovered without detectable bias (for example, 0.195 and 0.200 for a true $K_{\rm eff}$ of 0.20), because an offspring at sub-kilometre distance falls in its parent's cell and its delay remains visible, so that only the spatial scale of the kernel goes unresolved. We then refitted the real events in continuous space, with a triggering kernel resolved down to 50~m and a sub-kilometre site-susceptibility field built only from events more than 30 days apart. This improves the out-of-sample log-likelihood by 1.30 nats per event over the $0.25^{\circ}$ setup, mostly through the site field, which captures failures that recur at the same location years apart. The reporting-normalized branching parameter falls from 0.152 (95\% interval 0.121--0.185) to 0.094 (0.074--0.116). With the site field in place, resolving the triggering kernel below 1~km changes it only within its uncertainty (0.094 versus 0.078 with the $0.25^{\circ}$ kernel, and 0.075 versus 0.071 once possible repeat reports are removed). Lastly, replacing $0.25^{\circ}$ rainfall with 1-km rainfall leaves both the branching parameter (0.100 versus 0.097) and the predictive skill unchanged. Higher resolution therefore sharpens the description of the exogenous component without uncovering additional endogenous dependence (Supplementary Fig.~2).

\begin{table}[t]
\centering
\caption{\textbf{Fitted trigger-kernel parameters (IMERG forcing).} Branching parameter $K$, Omori parameters $c_0$ and $p$, spatial scale $d_0$, spatial decay exponent $q$ and mark-productivity coefficient $a$ for the classic and full models in each region, from the fits reported in the main experiment. The temporal kernel is supported on lags of 1--30 days.}
\label{tab:kernel}
\begin{tabular}{llcccccc}
\hline
Region & Model & $K$ & $c_0$ & $p$ & $d_0$ (km) & $q$ & $a$ \\
\hline
CONUS & classic & 0.154 & 0.01$^{\dagger}$ & 1.10 & 12 & 0.01$^{\dagger}$ & $+0.12$ \\
CONUS & full & 0.053 & 0.02 & 0.84 & 17 & 0.80 & $+0.04$ \\
South Asia & classic & 0.333 & 0.01$^{\dagger}$ & 0.73 & 18 & 0.26 & $-0.47$ \\
South Asia & full & 0.067 & 0.01$^{\dagger}$ & 0.75 & 22 & 1.47 & $-0.67$ \\
Philippines & classic & 0.220 & 0.01$^{\dagger}$ & 1.15 & 10 & 0.01$^{\dagger}$ & $-0.24$ \\
Philippines & full & 0.072 & 0.01$^{\dagger}$ & 1.17 & 5 & 0.01$^{\dagger}$ & $-0.68$ \\
\hline
\multicolumn{8}{l}{$^{\dagger}$Parameter at optimizer bound.} \\
\end{tabular}
\end{table}

We also checked how far the full model is statistically consistent with the data (Supplementary Fig. 1). Under Ogata's transformed-time residual analysis \cite{ogata1988statistical}, a correctly specified model converts the catalog into a unit-rate Poisson sequence. A Kolmogorov--Smirnov (KS) test of that transformation rejects the homogeneous Poisson baseline everywhere ($p \le 2.02 \times 10^{-10}$), and its nominal $p$-values for the full model are 0.247, 0.0501 and 0.404 in CONUS, South Asia and the Philippines. These nominal values are biased towards acceptance because the parameters are estimated from the same events and the calendar-year reporting terms force fitted and observed counts to agree in every training year. Under the conditional Monte Carlo reference distribution described in Methods, the corresponding tail probabilities are $4.5\times10^{-4}$, $5\times10^{-5}$ and $5.4\times10^{-3}$ in CONUS, South Asia and the Philippines, respectively (Supplementary Table 2). Thus, the observed KS statistic is more extreme than at least 99\% of the simulated statistics in all three regions. Because the model is not refitted in these simulations, these values diagnose residual temporal structure but should not be interpreted as fully calibrated goodness-of-fit p-values or formal parametric-bootstrap rejections. 
Out-of-sample aggregate calibration is good in CONUS and the Philippines but poor in South Asia: over the test window the model expected 1,340 CONUS events against 1,300 observed (ratio 1.03) and 134 Philippine events against 131 (ratio 1.02), but only 468 South Asian events against 734 (ratio 0.64). The South Asian shortfall is consistent with the reporting drift: reporting there grew threefold over the catalog period, and the year-level reporting terms are frozen at their last training value, so growth after 2014 is only partially absorbed by the attention term. A Gorkha-earthquake explanation---elevated post-seismic landslide rates in Nepal\cite{kincey2021evolution,rosser2021changing}---is not supported as the primary driver: the expected-to-observed ratio inside a Nepal bounding box (0.73) is no worse than outside it (0.61), so the shortfall is region-wide (Supplementary Table~6). 
In sum, the full model shows systematic lack of fit under the conditional residual diagnostic in every region and under-predicts the South Asian rate level out of sample. Claims of predictive adequacy therefore apply primarily to ranking and, for CONUS and the Philippines, to the aggregate rate level. They do not show that the model fully reproduces the catalog-generating process. The residual triggering we report is thus estimated under an approximate model, the one with the highest held-out likelihood among those compared (Table~\ref{tab:ablation}).

\subsection*{Correcting the attribution outperforms NASA warning systems out of sample}

The endo--exo decomposition is not only useful for interpreting the model, it also improves its operational performance. We benchmarked ETAS-R against both generations of NASA's Landslide Hazard Assessment for Situational Awareness (LHASA): v1, which combines IMERG rainfall percentiles with a static susceptibility map through a heuristic decision tree \cite{kirschbaum2018satellite}, and the more recent v2, an XGBoost classifier that additionally incorporates Soil Moisture Active Passive (SMAP) wetness and snow \cite{stanley2021datadriven}.

To make the comparison meaningful, we evaluated the models at matched alert footprints, following the principle that warning systems should be compared at a common alerted area \cite{mohler2015randomized}. At the footprint used by LHASA v1, ETAS-R captures substantially more landslides across all three regions, while also achieving markedly higher discrimination (Fig.~\ref{fig:skill}). The full relationship between alerted area and event capture is shown in Fig.~\ref{fig:skill}; the comparison is therefore not tied to a single operating point, but reflects a consistent advantage across the range of alert budgets.

LHASA v2 provides a more stringent comparison. We restrict the analysis to the period for which SMAP observations are available and evaluate both models on exactly the same test window and observation indices. ETAS-R retains a clear advantage at the most operationally relevant end of the alert spectrum: when only a small fraction of cell-days is flagged, it captures a substantially larger share of landslides than LHASA v2, with the difference narrowing as the alert footprint expands. This pattern is reflected in the corresponding AUC values, although the absolute AUCs should not be compared directly with those from the longer LHASA v1 window because the evaluation periods differ.

Two features of this comparison are worth keeping in mind. First, the comparison is conservative with respect to ETAS-R: its parameters were estimated using data available before 2015, whereas the training period of LHASA v2 overlaps the test interval. Second, ETAS-R is fitted regionally, whereas LHASA v2 is designed as a single global system. The latter distinction makes the comparison retrospective rather than a direct assessment of how the two approaches would perform in deployment. Even with these caveats, the results show that a relatively simple decomposition—a covariate-driven background, an explicit reporting-intensity component, and a short triggering kernel—can substantially improve event capture under a strict alert-area constraint.

The gain is not simply a consequence of static geography. The spatial background $\mu(c)$ alone provides strong overall discrimination, but performs much less well when attention is restricted to the most highly ranked cell-days. On the same 2015--2017 test window, the full model captures roughly twice as many events in this strictest alert budget as the static background. This contrast suggests that the operational gain comes primarily from the dynamic components of ETAS-R rather than from the geographical structure captured by $\mu(c)$. The strong AUC of the static background partly reflects its ability to distinguish landslide-prone areas from large numbers of easy negative cases, rather than to identify when and where events are most likely to occur.

\subsection*{A storm sequence at event level}

To illustrate how the model decomposes the modeled intensity during an extreme sequence, we examine the storms of 7–9 December 2015 (Fig.~\ref{fig:storm}). A succession of Pacific storms swept the northwestern United States during this period, generating a dense burst of reported landslides in the CONUS catalog. The region is prominent in previous analyses of storm-related clustering in the catalog \cite{benz2019global}, and 62 events are cataloged CONUS-wide on the three days of the sequence.
A stationary-background model can explain such a burst only by attributing later events to triggering by earlier ones. 
In the full model, the background instead rises and falls with the measured IMERG rainfall, matching the timing of each pulse of the storm. It accounts for 96\%, 77\% and 76\% of the modeled intensity on the three successive days, and the triggered component for the remainder. The decomposition has a limit, however: the model under-predicts the sequence total (28.7 expected vs 62 observed; day one 6.1 vs 19). 
As in the South Asian test window, the model ranks the right days and places but underestimates the rate level, the same distinction between ranking and level seen in the aggregate calibration.
This event-level decomposition also makes the forecasts easier to interpret. 
The intensity of each alert can be traced to rainfall, susceptibility, reporting, and triggering terms. Each component can then be examined independently \cite{mondini2023deep}.

\subsection*{Additional model complexity yields limited gains}

We also tested three extensions that might reasonably be expected to improve the model (Supplementary Tables~3--5). None improved both likelihood and discrimination consistently across regions. Soil moisture, for example, adds information that is largely redundant with the rainfall forcing already present in the model. Adding ERA5-Land volumetric soil-water content to the Philippine model reduces the in-sample AIC, but produces almost no improvement out of sample, with only a negligible change in both log-likelihood and AUC. This is consistent with reanalysis soil wetness acting largely as a smoothed representation of the rainfall signal already captured by the model \cite{wicki2021simulated,felsberg2021global,zhao2021assessing}.

A nonlinear rainfall response provides a somewhat different result. The hinge formulation improves out-of-sample likelihood in all three regions, but has essentially no effect on discrimination in CONUS and South Asia and slightly reduces it in the Philippines. We therefore retained the simpler linear rainfall response.

The effect of allowing the reporting level to recalibrate over time is more informative. It does not improve regions where the fixed reporting level is already well calibrated, and slightly worsens their out-of-sample likelihood. In South Asia, however, where the training-period calibration underestimates the subsequent event rate, rolling recalibration brings the expected-to-observed ratio from 0.64 to approximately one and substantially improves the predictive likelihood, while leaving AUC essentially unchanged. This provides an independent check on the reporting-drift diagnosis shown in Supplementary Fig. 1e.

Taken together, these experiments help define the limits of the model. At daily and cell-level resolution, rainfall, terrain and an explicit reporting-intensity term account for most of the signal that can be recovered from the data. Additional physical or nonlinear structure adds little, whereas a simple recalibration of the reporting level can matter when the reporting process has changed between training and prediction. The results therefore support retaining the simpler model while identifying reporting drift, rather than additional physical complexity, as the main source of the remaining regional discrepancy.

% ----- Figure 3 -----
\begin{figure}[t]
\centering
\IfFileExists{figures/fig3.pdf}{\includegraphics[width=\textwidth]{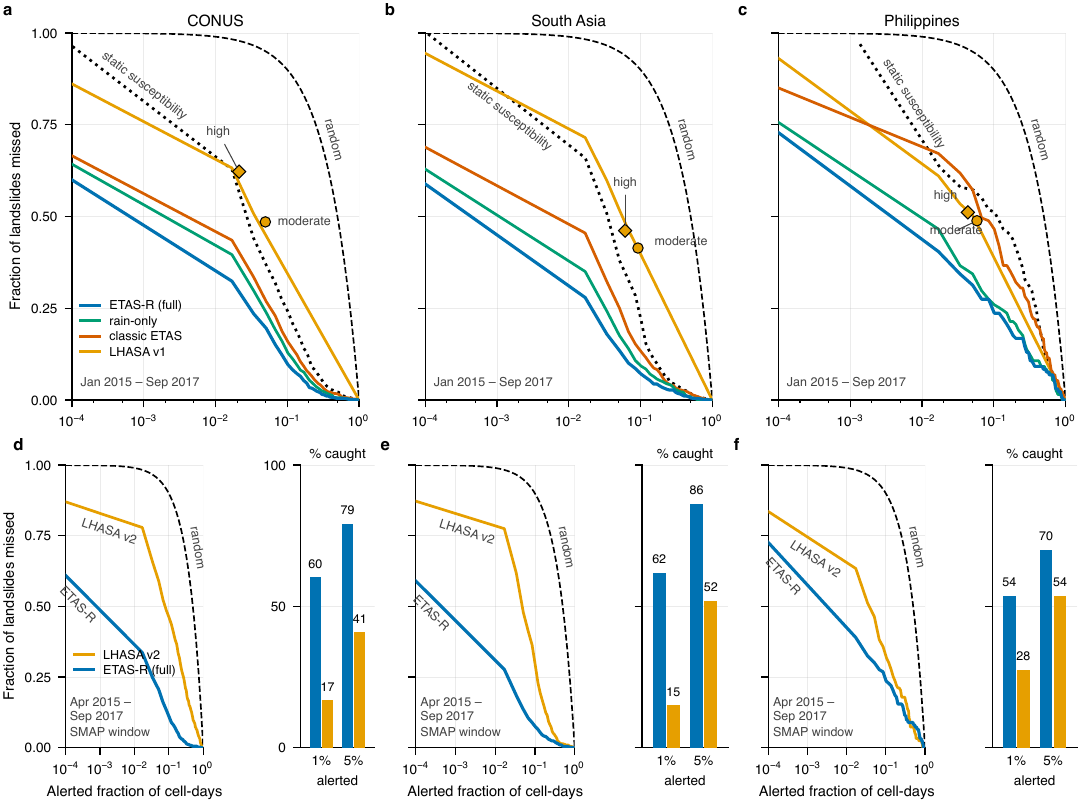}}{\fbox{[Figure 3: figures/fig3.pdf not found]}}
\caption{\textbf{Out-of-sample skill versus NASA's operational landslide-alert systems.}
\textbf{a}--\textbf{c}, Molchan error diagrams---fraction of landslides missed versus fraction of cell-days under alert (logarithmic scale; lower left is better)---over the full test window (1 January 2015 to 30 September 2017) for CONUS (\textbf{a}, 1{,}300 landslides), South Asia (\textbf{b}, 734) and the Philippines (\textbf{c}, 131); all models are fitted only on pre-2015 data. Curves: full ETAS-R (blue), rain-only (green), classic ETAS (vermilion), the operational system LHASA v1 (orange) and a static-susceptibility ranking (black dotted); the dashed diagonal is random alerting. Filled symbols mark LHASA v1's categorical operating points (diamond, high; circle, moderate-or-high). At the moderate-or-high alerted area (4.95\%, 9.21\% and 5.83\% of cell-days), LHASA v1 catches 51\%, 59\% and 51\% of landslides; ETAS-R alerting the same area catches 80\%, 92\% and 70\%. AUC in the order a/b/c: static susceptibility 0.9213/0.9272/0.7849; classic ETAS 0.9446/0.9478/0.8027; rain-only 0.9554/0.9609/0.8827; ETAS-R 0.9650/0.9694/0.8904; LHASA v1 0.7391/0.7588/0.7354.
\textbf{d}--\textbf{f}, Same comparison against LHASA v2 (XGBoost), restricted to the window in which its SMAP soil-moisture input exists (1 April 2015 to 30 September 2017; 1{,}177/707/123 landslides); ETAS-R is re-evaluated on this identical window, so these scores are not comparable with \textbf{a}--\textbf{c}. Bars: percentage of landslides caught at each model's top-ranked 1\% and 5\% of cell-days. AUC on this window: ETAS-R 0.9625/0.9691/0.8927; LHASA v2 0.8210/0.9111/0.8707. Two asymmetries pull in opposite directions: LHASA v2's training period overlaps this evaluation window, which favors LHASA; conversely, ETAS-R is a regional fit evaluated retrospectively, whereas LHASA v2 is a deployed global system.}
\label{fig:skill}
\end{figure}

% ----- Figure 4 -----
\begin{figure}[t]
\centering
\IfFileExists{figures/fig4.pdf}{\includegraphics[width=\textwidth]{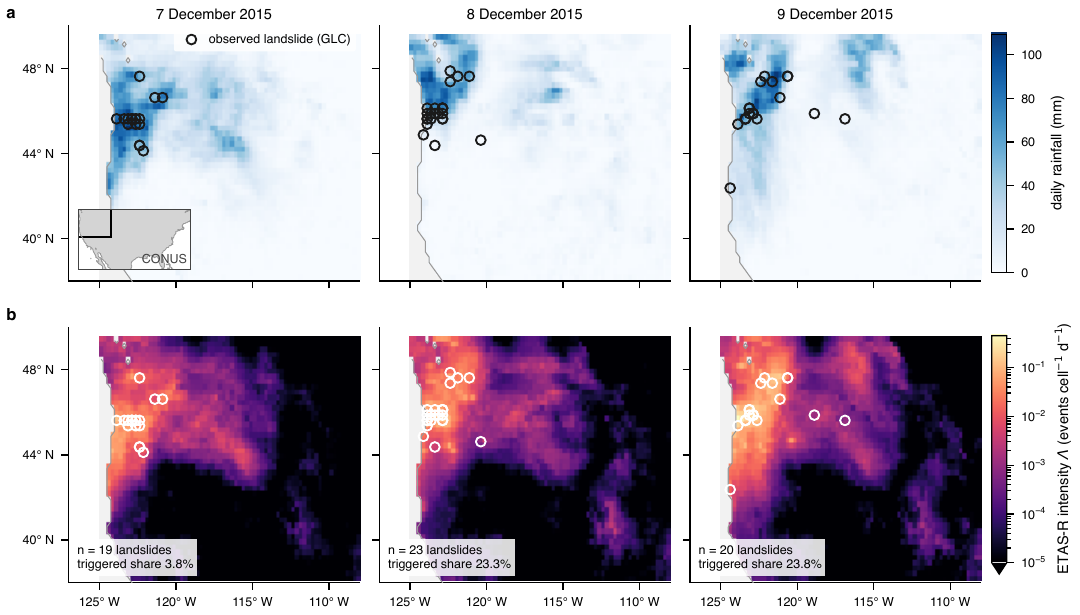}}{\fbox{[Figure 4: figures/fig4.pdf not found]}}
\caption{\textbf{Anatomy of the Pacific Northwest storm sequence of 7--9 December 2015: decomposition and limits.}
\textbf{a}, Daily rainfall (IMERG, mm; shared linear color scale) on 7, 8 and 9 December 2015 over the Pacific Northwest (window 127--108$^{\circ}$\,W, 38--50$^{\circ}$\,N; the inset locates it within CONUS).
\textbf{b}, Conditional intensity $\Lambda$ of the full ETAS-R model (expected events per 0.25$^{\circ}$ cell per day; shared logarithmic color scale, saturated below $10^{-5}$). The model is fitted on pre-2015 data and evaluated on all of CONUS; only the display is zoomed. Open circles mark landslides reported that day in the Global Landslide Catalog, at their grid-cell centers: $n=19$, 23 and 20 events CONUS-wide (one event on 7 December lies east of the window). Annotations give the observed count and the triggered share of total modeled intensity (3.8\%, 23.3\% and 23.8\%); CONUS-wide expected counts are 6.1, 7.2 and 15.4 events against 19, 23 and 20 observed, an under-prediction during this extreme sequence discussed in the main text. The intensity peak migrates with the storm rather than reproducing the static susceptibility pattern, and the self-excited share grows as triggered contributions from earlier failures accumulate.}
\label{fig:storm}
\end{figure}

% ======================= DISCUSSION =======================
% ==========================================================================
% DISCUSSION (~1,000 words; 5 blocks D1-D5, no subheadings)
% ==========================================================================

\section*{Discussion}

Our results show that much of the apparent self-excitation in regional landslide catalogs is generated by incompletely represented external forcing and observation variation rather than by an endogenous cascade. Incorporating measured rainfall, terrain and reporting covariates reduces the branching parameter by 65\% in CONUS, 80\% in South Asia and 67\% in the Philippines. The fitted share of intensity associated with previous events decreases from 0.64, 0.61 and 0.24 to 0.28, 0.24 and 0.11, respectively. More importantly, a rainfall-only model predicts held-out events better than covariate-free ETAS in every region, despite containing no self-exciting term. The central conclusion therefore does not depend only on how the fitted intensity is decomposed: measured external forcing provides more out-of-sample predictive information than the substantial event-to-event dependence inferred when that forcing is omitted.

This result provides an empirical demonstration of the endo--exo identification problem in a system whose dominant external driver can be observed independently of the event catalog. In seismology, finance, crime and epidemiology, changes in the estimated branching ratio after allowing for a more flexible background have been interpreted as indirect evidence that unmodelled forcing had been assigned to endogenous activity \cite{hainzl2005detecting,llenos2013modeling,kumazawa2014nonstationary,filimonov2015apparent,omi2017hawkes,reinhart2018selfexciting,petrillo2024fluids}. Landslides provide an unusually direct test because rainfall is measured separately by satellite products. In the two largest catalogs, replacing CHIRPS with IMERG reduces the estimated branching parameter while leaving the event-linked kernel unchanged. The Philippines does not show the same additional product-dependent reduction, and the corresponding estimates are statistically indistinguishable. Nevertheless, both rainfall products reproduce the large reduction relative to the model containing no rainfall. 
The comparison is observational, with no experimental manipulation of rainfall, and is consistent with apparent endogeneity absorbing unresolved forcing.

The result sharpens previous evidence that many cataloged landslides occur in clusters generated by common storms \cite{benz2019global,banfi2024temporal}. Such clusters can appear endogenous to a stationary-background model because, after the first landslides have occurred, preceding events are the only available variables with which to explain the subsequent burst. ETAS-R changes that attribution by allowing the background intensity to rise and move with the measured storm. A statistically supported event-linked component remains after this adjustment, but it cannot be identified uniquely as physical landslide-to-landslide triggering. This component scales as a linear response: with the fitted background and triggering fields held fixed, the event rate grows linearly with the triggering contribution (exponent 1.02, Supplementary Note~5), as reported for coronal mass ejections, whereas solar flares respond quadratically\cite{lippiello2008different}. Clustering driven by a common forcing also produces a linear response, so linearity alone cannot distinguish self-excitation from shared forcing. That distinction rests on the measured covariates. Unresolved sub-cell rainfall, shared susceptibility, delayed reporting and multiple records of the same failure can generate similar short-lag dependence. Collapsing catalog entries within 3 days and 10~km of an earlier event leaves the residual approximately unchanged in CONUS and South Asia but reduces it by more than half in the Philippines, where a larger share of the residual is therefore short-range; the collapse, however, removes genuine short-range triggering together with any duplicate records. In the Philippines, the reconstructed temporal kernel lacks the strong concentration at lags of 1--3 days that re-reports filed within a few days would produce, so such re-reports do not dominate the residual there, although re-reports after longer delays cannot be excluded. Moreover, the daily, $0.25^{\circ}$ model cannot resolve the hillslope-scale path dependence observed over tens of metres and years to decades in multi-temporal inventories \cite{samia2017landslides,samia2020dynamic,marc2015transient,tanyas2021closer,chen2024recurrent,temme2020future}. Within the 1--30-day support of the kernel, however, the grid does not hide additional dependence. Where events are located to within 1~km and rainfall is available on a 1-km grid, in western Washington and Oregon, resolving triggering, site susceptibility and rainfall below 1~km improves out-of-sample prediction substantially and lowers the branching parameter relative to the $0.25^{\circ}$ analysis, while refining the triggering kernel alone changes it only within its uncertainty. Synthetic triggering injected at 0.5--2~km is also recovered without bias on the $0.25^{\circ}$ grid (Supplementary Note~4). The dominance of the exogenous component therefore holds from 25~km down to below 1~km. We therefore interpret the residual as a practical upper bound on physical triggering at the spatial and temporal scales represented here, rather than as a direct estimate of a causal cascade.

Explicit modelling of the observation process is also necessary. The GLC is derived largely from media reports and contains pronounced temporal changes, weekly cycles and bursts of attention \cite{kirschbaum2010global,petley2012global,dandridge2023spatial}. The reporting term included here prevents all such variation from being assigned automatically to either rainfall or preceding landslides, but it remains a relative intensity modulation rather than a complete detection model. It cannot recover events that were never reported, and it has not been validated against an independent time series of media coverage. South Asia exposes this limitation: ETAS-R retains strong ranking performance but predicts only 468 of 734 held-out events. Rolling recalibration of the reporting level corrects this aggregate shortfall while leaving AUC nearly unchanged, supporting continued reporting drift as the likely explanation. Attribution in this region is therefore informative about relative hazard ranking but less reliable for absolute event rates. More generally, estimates of event-linked dependence remain conditional on both the forcing covariates and the observation model.

The improved attribution is accompanied by substantially sharper retrospective hazard ranking. At the top-ranked 1\% of cell-days, ETAS-R captures 60\%, 62\% and 54\% of held-out landslides in CONUS, South Asia and the Philippines, compared with 17\%, 15\% and 28\% for the reproduced historical LHASA v2 benchmark. Thus, at the same restricted alert budget, the model captures 1.9--4.1 times more cataloged events. This comparison does not establish superiority over the current operational LHASA system: ETAS-R is fitted regionally, the analysis is retrospective and the benchmark reproduces a historical LHASA version. It nevertheless shows that separating measured forcing, place-specific susceptibility, reporting variation and residual event-linked dependence can concentrate a much larger fraction of observed events within a limited monitoring footprint. Such concentration could support more targeted surveillance, preparedness and allocation of emergency-response resources. Whether it improves real warnings, reduces missed hazardous events or ultimately prevents losses and saves lives must be established through prospective evaluation.

The analysis has several limitations. First, it concerns reported landslides, and the catalog does not come from systematic observation of all failures. Incompleteness that does not depend on landslide size lowers the inferred branching parameter but does not remove the classic-to-full reduction, which persists in catalogs thinned at random, with spatially varying detection and with secular growth of reporting (Methods and Supplementary Note~6). Such incompleteness cannot, however, be corrected without an independent detection model. Satellite-derived inventories and other spatially complete observations will be required to separate physical dependence from reporting artifacts more decisively. Second, day-resolution timestamps prevent the ordering of events within a day; same-day dependence is therefore excluded from the triggering kernel, whereas lags longer than 30 days are outside its support. Third, daily rainfall assigned to an event day can include precipitation occurring after the unknown event time, although shifting the rainfall covariates back by one day leaves the central results essentially unchanged in the Philippine CHIRPS models, where this check was run. Fourth, event reports may reach a live system too late to contribute immediately to its history-dependent terms. The rainfall-forced background is unaffected by such latency, but the practical value of the event-linked and attention components will depend on reporting speed. Fifth, after reproducing the annual-count constraints imposed by fitting, the observed transformed-time statistic remains more extreme than at least 99\% of the conditional Monte Carlo replicates in every region (Methods). Because the fitted model is not re-estimated in these simulations, this is evidence of residual structure, short of a fully calibrated formal rejection. The full model has the highest held-out likelihood of those compared, but it remains an approximation to the catalog, and the residual $K$ is an estimate under that approximation. Finally, the current evaluation uses observed rainfall. Replacing it with forecast rainfall is necessary to determine forecast lead time and prospective warning skill \cite{khan2022global}.

These limitations do not alter the principal conceptual result: a branching parameter estimated from an incompletely forced, imperfectly observed catalog measures the dependence left unexplained by the modeled drivers, susceptibility and observation process, and should be interpreted conditionally on them.
For landslides, independently observed rainfall shows that this residual can shrink markedly as the external forcing is represented more completely. The same caution applies to other clustered event streams for which exogenous drivers or observation intensity are missing: an estimated branching parameter should be interpreted as conditional on what the model can observe, not as an intrinsic constant of the underlying system.

% ======================= METHODS =======================
% ===================================================================
% METHODS — LaTeX fragment (no preamble). Sources: FACTS.md + src/ code.
% ===================================================================
\section*{Methods}

\subsection*{Global Landslide Catalog and cleaning}
We used NASA’s Global Landslide Catalog (GLC) \cite{kirschbaum2010global,kirschbaum2015spatial}, a global inventory compiled from media reports and other sources and focused on rainfall-triggered landslides. We restricted the analysis to records with valid dates and coordinates, removing implausible locations and the $(0,0)$ geocoding placeholder. The study period was limited to 1 January 2007 to 30 September 2017, for which GLC coverage is established.

We retained events attributed to hydro-meteorological triggers, including downpour, rain, continuous rain, tropical cyclone, monsoon, flooding, and snow or snowmelt. Events attributed to non-meteorological causes, such as earthquakes, mining, construction, or volcanic activity, were excluded. Records with an unknown trigger were retained and flagged, since the GLC is by construction dominated by rainfall-triggered failures. We further excluded events with a reported location accuracy worse than 25~km and collapsed same-day records within 1~km of one another to avoid duplicate entries.

Each event carries a reported ordinal size class, ranging from small to catastrophic and coded from 0 to 4, which we use as the event mark. Temporal resolution is constrained by the catalog itself: 43.9\% of cleaned events have the placeholder timestamp 00:00, indicating a date but no time of day. A continuous-time, sub-daily Omori decay is therefore not identifiable from these data, and we formulate the model at daily resolution.

After these filters, the catalog contains 6,009 events: 3,311 in the conterminous United States (CONUS), 2,019 in South Asia, and 679 in the Philippines.

\subsection*{Study regions, space--time grid and exposure}
We selected three rectangular domains where GLC reporting density is comparatively high: CONUS ($125^{\circ}$--$66.5^{\circ}$W, $24.5^{\circ}$--$49.5^{\circ}$N), South Asia ($68^{\circ}$--$98^{\circ}$E, $5^{\circ}$--$36^{\circ}$N), and the Philippines ($116^{\circ}$--$127^{\circ}$E, $4^{\circ}$--$21^{\circ}$N). The model is defined on a $0.25^{\circ}$ grid with daily time steps. This resolution balances the spatial resolution of the forcing products (0.1$^{\circ}$--0.25$^{\circ}$) with the positional uncertainty of the GLC, which can be as large as 25~km.

Only land cells, defined below, are active in the model. This gives 16{,}920 active cells in CONUS, 9{,}106 in South Asia, and 730 in the Philippines. Across the 3,926-day study period, these correspond to 66.4M, 35.8M, and 2.9M cell-days of exposure, respectively. Events assigned to inactive coastal cells are mapped to the nearest active cell when that cell lies within a strict distance tolerance; otherwise, the event is excluded.

We use 2007--2014 for model training and reserve the period from 1 January 2015 onward for out-of-sample evaluation. The test window contains 1,300 events in CONUS, 734 in South Asia, and 131 in the Philippines. Exposure is followed through 30 September 2017, although the final cataloged event occurs on 2 September 2017.

\subsection*{Rainfall forcing: IMERG and CHIRPS processing and grid alignment}
Two independent daily precipitation products force the background: the Integrated Multi-satellitE Retrievals for GPM (IMERG) Final Run V07 daily product at $0.1^{\circ}$ (GPM\_3IMERGDF\allowbreak.07) and the Climate Hazards Group InfraRed Precipitation with Station data (CHIRPS) v2.0 at $0.25^{\circ}$. The model grid is the CHIRPS grid; IMERG is conservatively averaged onto the $0.25^{\circ}$ cells by binning on cell edges. 
The land mask is derived from CHIRPS for all forcing products, so that every comparison uses the same domain. From daily rainfall $r$ we build causal features: $\log(1+r)$; antecedent sums over 3, 7 and 30 days; an antecedent precipitation index with exponential decay 0.95; each paired with a climatology-relative version (see below); and annual harmonics ($\sin$, $\cos$ of day of year). These twelve features form the rainfall covariate set.

\subsection*{Terrain covariates and climatological normalizers}
Static terrain covariates come from the Copernicus DEM GLO-90 (90~m)\cite{trevisani2023global}, aggregated per $0.25^{\circ}$ cell: mean elevation, relief, mean slope, 90th-percentile slope and the fraction of terrain steeper than $15^{\circ}$ (relief and elevation log-transformed). They enter as background covariates rather than being folded into the spatial field $\mu(c)$, so that the model estimates explicit coefficients and the expectation--maxi\-mization (EM) exposure denominator (below) separates terrain susceptibility from event history; the gain is on cells without any past reported landslide. The climatological normalizers, the wet-day 95th-percentile rainfall $p_{95}(c)$ and mean annual rainfall, scale the relative rainfall features, because 50~mm of rain in an arid and in a humid cell are not the same event. They are computed strictly on days before 1 January 2015, so that training-period features contain no test-period statistics.

\subsection*{Exploratory clustering, forcing and reporting statistics}
The exploratory statistics reported in Results and Fig.~\ref{fig:eda} are defined as follows. 

\emph{Excess space--time clustering} is measured by counting event pairs occurring within 7 days and 50~km of each other, using the haversine distance. As a null model, we randomly permute event locations 40 times while keeping their event days fixed. This preserves the day-by-day regional event counts, and therefore the seasonal cycle and regional storm peaks, while removing the local coupling between event location and timing that can arise from shared storms or event-to-event triggering. We report the excess as the ratio of the observed count to the null mean, and its significance as $z = (\text{observed} - \text{null mean})/\text{null sd}$ using a two-sided statistic.

\emph{Rainfall trigger curves} are obtained by grouping cell-days according to same-day rainfall in fixed, approximately logarithmic bins with edges at 0, 1, 2, 5, 10, 20, 40, 80, 160 and 1{,}000~mm. For 7-day antecedent rainfall, expressed relative to local climatology, the bin edges are 0, 0.5, 1, 2, 4, 8, 16 and 32, followed by an open upper bin. For each bin, the lift is defined as the event rate per cell-day divided by the regional event rate across all cell-days.

\emph{Reporting statistics} quantify temporal variation in catalog completeness. The weekly-cycle amplitude is the difference between the maximum and minimum day-of-week relative rates, where each rate is the number of events reported on that day divided by the mean across the seven days. The amplitude is therefore zero when reporting has no weekly structure. We interpret the weekly cycle as a property of reporting because landslide occurrence has no physical weekly forcing: in the same data, the weekly modulation of rainfall is small and out of phase with that of the reports (in the Philippines, Friday has the highest mean IMERG rainfall, 5\% above the weekly mean, and the lowest number of reported landslides, 26\% below it). This is why $\nu(t)$ contains day-of-week indicators. The yearly reporting ratio is the mean annual event count during the final three study years divided by the corresponding mean during the first three years.

\subsection*{Model specification}
The count $N(c,t)$ of landslides in cell $c$ on day $t$ is Poisson with mean
\begin{equation}
\Lambda(c,t) \;=\; \nu(t)\,\Bigl[\, \underbrace{\mu_0\,\mu(c)\,e^{\boldsymbol{\beta}^{\top}\mathbf{x}(c,t)}}_{B(c,t)\ \text{(forced background)}} \;+\; \underbrace{K \!\!\sum_{i\,:\,1\le t-t_i\le L}\!\! \kappa(m_i)\, g(t-t_i)\, f(c_i\!\to\! c)}_{T(c,t)\ \text{(self-excitation)}} \,\Bigr],
\label{eq:intensity}
\end{equation}
where $\nu(t)$ is the relative reporting-intensity term, $\mu_0$ a global scale, $\mu(c)$ a non-parametric susceptibility field normalized to unit mean, $\mathbf{x}(c,t)$ the rainfall/terrain covariates with coefficients $\boldsymbol{\beta}$, and the sum runs over past events $i$ at cell $c_i$, day $t_i$, with mark $m_i$. The covariate vector $\mathbf{x}(c,t)$ has up to seventeen standardized components: the twelve rainfall features of cell $c$ on day $t$ defined above (current and antecedent rainfall, each also relative to local climatology, and two seasonal harmonics) and the five static terrain covariates of cell $c$. The media-attention indices enter $\nu(t)$ and are not part of $\mathbf{x}$. The background is log-linear, the point-process analogue of a Poisson regression with an offset: $\mu(c)$ carries the time-invariant susceptibility of each cell that the covariates do not explain, and $e^{\boldsymbol{\beta}^{\top}\mathbf{x}(c,t)}$ the modulation by forcing. The decomposition assumes that a given standardized forcing anomaly multiplies the background of every cell by the same factor. The climatology-relative features make that anomaly local, and a piecewise-linear (hinge) extension that relaxes log-linearity raises the out-of-sample likelihood modestly in all three regions but leaves discrimination essentially unchanged (Supplementary Table~4), so we retain the simpler log-linear form. The two factors are separately identifiable because $\mu(c)$ is constant in time while the rainfall features vary from day to day. The field $\mu(c)$ is estimated non-parametrically by the EM update below, whose exposure denominator removes from it the part of the event density that the covariates already explain, and $\boldsymbol{\beta}$ by maximum likelihood given $\mu(c)$. This is an epidemic-type aftershock sequence (ETAS) structure\cite{hawkes1971spectra,ogata1988statistical,ogata1998spacetime} whose background is forced by observed covariates rather than stationary\cite{kumazawa2014nonstationary}. The temporal kernel is a discrete Omori--Utsu law\cite{utsu1995centenary} on lags $1,\dots,L$ ($L=30$ days), normalized to unit sum:
\begin{equation}
g(\ell) \;=\; \frac{(\ell + c_{0})^{-p}}{\sum_{\ell'=1}^{L} (\ell' + c_{0})^{-p}}, \qquad \ell = 1,\dots,L .
\label{eq:omori}
\end{equation}
Lag~0 is deliberately excluded: with daily dates, two same-day landslides cannot be causally ordered, so their co-occurrence must be explained by the shared rain field, not by self-excitation. The spatial kernel is a power law normalized to unit sum over the neighborhood $\mathcal{N}(c_i)$ of cells within 150~km of the source:
\begin{equation}
f(c_i\!\to\! c) \;=\; \frac{\bigl(d_{ic}^{\,2} + d_0^{\,2}\bigr)^{-(1+q)}}{\sum_{c'\in\mathcal{N}(c_i)} \bigl(d_{ic'}^{\,2} + d_0^{\,2}\bigr)^{-(1+q)}},
\label{eq:spatial}
\end{equation}
with $d_{ic}$ the inter-cell distance. We use power laws, as in spatio-temporal ETAS\cite{ogata1998spacetime}, because they impose no characteristic delay or distance and let the data weight short and long separations. The choice is checked against exponential kernels in two ways (Supplementary Note~5). When the temporal kernel is left free in the stochastic reconstruction described below, the reconstructed kernel is better described by an Omori--Utsu law than by an exponential in all six fits (by 10 to 183 log-likelihood units, Supplementary Fig.~3). In direct maximization on the Philippine catalog, exponential temporal or spatial kernels lower the likelihood while leaving the reduction of the branching parameter from the classic to the full model essentially unchanged.

The mark productivity is $\kappa(m_i)=e^{a(m_i-\bar m)}$, where $m_i$ is the GLC size class (small 0, medium 1, large 2, very large 3, catastrophic 4) and missing size classes are imputed at the mean mark. The exponential form is the standard ETAS productivity law applied to an ordinal magnitude proxy. Because the GLC size class is coarse (in the Philippines 82\% of the events are ``medium''), we checked that neither a constant productivity, $\kappa\equiv1$, nor a linear law, $\kappa\propto\max\{1+a(m_i-\bar m),\,0.01\}$, changes the conclusions (Supplementary Note~5), and the stochastic reconstruction below estimates a separate productivity for each class without any functional form. We normalize $\kappa$ to unit mean over the events used to fit the model, so that $E[\kappa(m_i)]=1$. Because the temporal and spatial kernels both sum to one, event $i$ has $K\kappa(m_i)$ expected direct offspring under unit reporting intensity, $\nu(t)=1$. Averaging over the fitted-event mark distribution therefore gives $K E[\kappa(m_i)]=K$. Thus, $K$ is the baseline branching parameter and, under this normalization, the mean branching ratio at unit reporting intensity, and $K<1$ is the corresponding subcritical regime. The reporting term changes the expected number of reported offspring. For event $i$, this number is
\begin{equation}
R_i=K\kappa(m_i)\sum_{\ell=1}^{L}g(\ell)\nu(t_i+\ell). 
\end{equation}
Because the scale of $\nu$ trades off against $\mu_0$ and $K$, the raw value of $K$ depends on the normalization convention adopted for $\nu(t)$. We therefore define the scale-invariant reporting-normalized summary
\begin{equation}
K_{\mathrm{eff}}=K\bar{\nu}_{\mathrm{train}}, 
\end{equation}
where $\bar{\nu}_{\mathrm{train}}$ is the unweighted mean reporting intensity over training days. Under the unit-mean normalization of $\kappa$, $K_{\mathrm{eff}}$ summarizes the expected reported reproduction level along the training reporting trajectory and is invariant under the transformation $\nu\rightarrow c\nu,\ K\rightarrow K/c$. It remains a summary and differs from the exact parent-weighted mean of $R_i$ in two respects: $\bar{\nu}_{\mathrm{train}}$ is an average over days instead of parent events, and it counts reported offspring only.
Switching terms off recovers the comparison models: $\boldsymbol{\beta}=\mathbf{0}$ without the media-attention indices gives the classic (covariate-free) ETAS, whose background is stationary apart from the calendar-year and day-of-week reporting terms, and $K=0$ a pure forcing model.

\subsection*{Reporting-intensity model $\nu(t)$}
The reporting-intensity term is log-linear, $\nu(t) = \exp\{\mathbf{z}(t)^{\top}\boldsymbol{\gamma}\}$, with a design matrix $\mathbf{z}(t)$ containing (i) calendar-year indicators for the training years (first year as reference), with post-training years inheriting the last training year, since the future reporting level cannot be known; (ii) six day-of-week indicators, absorbing the weekly news cycle; and (iii) two media-attention indices: exponentially discounted, severity-weighted sums of past regional events with memory constants $\tau = 3$ and $\tau = 20$ days, using only days strictly before $t$ (computed from events up to day $t-1$), log-transformed and standardized on the training window. Severity is weighted as $1 + \text{size class}$, on the assumption that larger events receive more media coverage. The attention terms are separated from physical triggering primarily by their spatial footprint: a media wave is spatially uniform over the region, whereas the triggering kernel $f$ is local. This separation is structural rather than absolute---a spatially uniform attention term operating on Omori timescales can absorb genuine triggering, a channel quantified directly by the simulation-recovery experiment (Supplementary Table~6), and we have no external validation of $\nu(t)$ against an independent measure of media coverage. Modeling reporting inside the likelihood is the analogue of under-reporting corrections in epidemic models\cite{bracher2021marginal}, motivated by the documented biases of media-derived inventories\cite{froude2018global,dandridge2023spatial}.

Two caveats bound the interpretation of $\nu(t)$. First, it is a relative modulation of the intensity, normalized to the reference year, and can exceed unity; it is not a detection probability. Second, the model is not a latent under-reporting (thinning) model: the likelihood describes the reported-event process directly, and events that never enter the catalog contribute neither to the likelihood nor to the triggering history---a thinned self-exciting process is not equivalent to one with rescaled intensity. The fitted parameters therefore describe the dynamics of reported events.

$\nu(t)$ multiplies both terms of Eq.~\eqref{eq:intensity} because it describes how intensely a landslide occurring on day $t$ enters the catalog, whatever its cause: the same news cycle and the same reporting level apply to a failure forced by the day's rain and to one that follows an earlier failure. Applying it to the background alone, $\Lambda=\nu B+KT$, would assume that triggered landslides are reported at a constant rate while forced landslides on the same day are not. We nevertheless fitted that variant in the Philippines (Supplementary Note~5). It changes the training log-likelihood by $+2.5$ (classic) and $+1.0$ (full model) and leaves out-of-sample skill unchanged (AUC 0.8906 versus 0.8904 for the full model). Because $K$ then multiplies an unmodulated term, it is directly comparable with $K_{\mathrm{eff}}$, and the classic-to-full reduction remains large (0.324 to 0.118, a factor of 2.7, against 3.4 in the reference specification).

Catalog incompleteness that does not depend on landslide size cannot be corrected without an independent detection model, but we can test whether it could produce the reduction of the branching parameter. Independent thinning lowers the expected number of reported offspring of a reported event in every model. Spatially varying detection is absorbed by $\mu(c)$, and secular changes in reporting by $\nu(t)$. We therefore thinned the Philippine catalog further, by about one half, in three size-independent ways (at random, with detection varying between cells and with detection rising from 30\% in 2007 to 80\% in 2017) and refitted both models (Supplementary Note~6). $K_{\mathrm{eff}}$ falls in both models, and the classic-to-full reduction persists in every thinned catalog (factors 2.8--7.4, against 3.4 for the observed catalog).

\subsection*{Train–test separation and forecasting protocol}

All parameters, including the initialization and EM updates of $\mu(c)$, are estimated using training data only, namely events and exposure before 1 January 2015. The triggering term is strictly causal, with the first contribution of an event appearing at $t_i+1$, and Eq.~\eqref{eq:omori} excluding lag~0. Climatological normalizers are also computed from pre-2015 data, while the attention index uses only information from previous days and year dummies are derived from the training years.

The covariates can be shifted back in time so that $\mathbf{x}(c,t)$ contains only information available before day $t$. The evaluation corresponds to a nowcast with lag~0, conditioned on the observed rainfall over the same day. This choice requires one qualification. The rainfall covariates for day $t$ use the complete daily accumulation. Thus, for an event occurring during day $t$, whose occurrence time is unknown in any case for the $\sim44\%$ of events assigned the midnight placeholder, the score for that day is a nowcast that uses the full daily forcing, including rain that may fall after the event. Operational forecasting systems would additionally be subject to product latencies that are not represented here.

We assessed the effect of this assumption through a lag-1 sensitivity test, in which all covariates were shifted back by one day and the Philippine CHIRPS models were refitted. The ETAS-R AUC changes from 0.8818 to 0.8805, the rain-only AUC from 0.8788 to 0.8720, and $K$ from 0.1123 to 0.1252. These changes do not alter any of the conclusions.

\subsection*{Estimation}
Parameters are estimated by maximizing the Poisson log-likelihood over training cell-days,
\begin{equation}
\ell(\theta) \;=\; \sum_{(c,t)\,\in\,\text{train}} \bigl[\, n(c,t)\,\log \Lambda(c,t) \;-\; \Lambda(c,t) \,\bigr],
\label{eq:loglik}
\end{equation}
with parameter vector $\theta = [\log\mu_0 \,|\, \boldsymbol{\beta} \,|\, \boldsymbol{\gamma} \,|\, \log K, \log c_0, \log p, \log d_0, \log q, a]$. Gradients with respect to $\log\mu_0$, $\boldsymbol{\beta}$, $\boldsymbol{\gamma}$ and $\log K$ are analytic (the intensity is linear in $\mu_0 e^{\boldsymbol{\beta}^{\top}\mathbf{x}}$ and $K$ given the kernels); the five kernel-shape parameters ($\log c_0, \log p, \log d_0, \log q, a$), each of which requires rebuilding the triggering field, are differentiated by finite differences with step $10^{-4}$. Optimization uses L-BFGS-B with bounds: $\log\mu_0 \in [-40, 10]$; each $\beta_k \in [-8, 8]$; each $\gamma_k \in [-6, 6]$; $K \in [10^{-4}, 0.95]$ (subcritical by construction); Omori $c_0 \in [0.01, 20]$ days and $p \in [0.3, 4]$; spatial $d_0 \in [1, 120]$~km and $q \in [0.01, 4]$; productivity $a \in [-1.5, 1.5]$. Covariates are standardized for conditioning. After the initial fit, $\mu(c)$ is re-estimated by three EM iterations of stochastic declustering\cite{zhuang2002stochastic,veen2008estimation} adapted to the discretized, non-stationary-background case. E-step: each training event receives a background probability $\phi_i = \nu(t_i) B(c_i,t_i) / \Lambda(c_i,t_i)$. M-step:
\begin{equation}
\mu(c) \;\propto\; \frac{\mathcal{S}\bigl[\textstyle\sum_{i:\,c_i = c} n_i\,\phi_i\bigr]}{\mathcal{S}\bigl[E(c)\bigr]},
\qquad
E(c) \;=\; \sum_{t\,\in\,\text{train}} \nu(t)\, e^{\boldsymbol{\beta}^{\top}\mathbf{x}(c,t)},
\label{eq:em}
\end{equation}
where $\mathcal{S}$ is a Gaussian spatial smoother (60~km bandwidth) and $E(c)$ is the exposure of cell $c$. The exposure denominator is essential: without it, $\mu(c)$ would measure where it rains rather than hillslope susceptibility. The field is renormalized to unit mean and mixed with 5\% uniform mass so no cell has exactly zero background, and the full likelihood is re-optimized after each update. An extended convergence trace in the Philippine full model shows that three iterations come close to the fixed point: in eight EM iterations from three different initializations of $\mu(c)$---the kernel-smoothed default, a uniform field and a log-normally perturbed field---all three trajectories converge monotonically to $K \approx 0.0708$ and training log-likelihood $-3674.3$ to $-3674.4$, independent of the initialization, and at the default three iterations $K = 0.0716$, within 1.2\% of the converged value (Supplementary Table~8). Iterating to the fixed point changes $K$ by at most 1.5\% in five of the six headline fits. The exception is the CONUS full model, in which $K$ keeps rising, from 0.0534 after three iterations to 0.0568 after twenty, without settling; the CONUS reduction factor would then be 2.72 rather than 2.89. We nevertheless use three iterations for every fit, so that all models share one procedure. Further iterations need not raise the likelihood, because the update of $\mu(c)$ solves a smoothed fixed-point equation rather than maximizing it: in the Philippine classic model the training log-likelihood falls at every update, from $-4443.0$ before the first to $-4448.2$. The analytic gradient was verified against central finite differences (Philippines, IMERG): maximum relative error $2.1\times10^{-9}$.

Equation~\eqref{eq:loglik} is the exact likelihood of the binned counts under the model. In the continuous spatio-temporal ETAS likelihood the compensator requires integrating each triggering kernel over the study region, which has no closed form and is the main source of approximation and boundary bias in that setting\cite{lippiello2014parameter}. Here the compensator is the sum of $\Lambda(c,t)$ over the finite set of active training cell-days, evaluated exactly without numerical quadrature. Spatial boundaries enter only through the normalization of $f$ (Eq.~\eqref{eq:spatial}), which is taken over the active land cells within 150~km of the source: triggered events are placed inside the study domain, and an event near the coast or the domain edge has the same expected number of offspring, $K\kappa(m_i)$, as an interior one. The kernel is thus conditioned on the domain, so no mass is lost outside it. Such a loss would bias $K$ downward for boundary events. In time, an event late in the training window contributes to the likelihood only on the training days that follow it, which is exact for the observed window. Events in the first 30 days of 2007 have no recorded parents before 1 January 2007, a burn-in effect limited by the 30-day support of $g$.

\subsection*{Uncertainty quantification}
Asymptotic standard errors come from the observed information matrix, computed by central finite differences of the log-likelihood gradient (analytic in $\mu_0$, $\boldsymbol{\beta}$, $\boldsymbol{\gamma}$ and $K$; numerical in the five kernel-shape parameters) and symmetrized; the covariance is its inverse, and 95\% confidence intervals on $K$ are formed on $\log K$ and exponentiated. These intervals are computed conditional on the EM-estimated background field $\mu(c)$ (60~km bandwidth, 5\% uniform floor) held fixed at its estimate; because the declustering that produces $\mu(c)$ trades off against $K$, conditional intervals are, if anything, narrower than unconditional ones, and we treat them as lower bounds on uncertainty; refitting the full model with the smoothing bandwidth reduced to 40~km or increased to 90~km moves $K$ by at most about $\pm$20\% (Supplementary Table~6), an order of magnitude less than the classic-to-full reduction. Because several kernel-shape parameters lie on optimizer bounds (Supplementary Table 1), we verified the headline intervals by profile likelihood over $\log K$, holding $\mu(c)$ fixed and re-optimizing all remaining parameters at each grid point: the profile intervals agree with the Wald intervals to within a few percent in all six fits (for example, CONUS full model 0.0386--0.0728 versus 0.0383--0.0743, Supplementary Table~6), and the CONUS full-model optimum is interior in every kernel-shape parameter. The Hessian was positive definite in all six uncertainty fits (classic and full models in all three regions). The significance of the $K$ reduction is tested on the log scale: with $d = \log K_{\text{classic}} - \log K_{\text{full}}$ and $s = (\mathrm{se}_1^2 + \mathrm{se}_2^2)^{1/2}$ from the two fits on the same catalog, treated as uncorrelated, the reduction ratio is $e^{d}$ with interval $e^{d \pm 1.96 s}$ and $z = d/s$, giving $z = 4.6$, $7.0$ and $3.1$ for CONUS, South Asia and the Philippines. The two fits share the catalog, and a paired parametric bootstrap demonstrates that treating them as uncorrelated is conservative: on catalogs simulated from the fitted Philippine full model, refitting both models and recomputing $d$ on each replicate gives an empirical spread of $d$ of ${\sim}0.19$, against the independence-based $s = 0.357$---the fits are strongly positively correlated, and the quoted $z$-values are conservative by roughly a factor of two. All $z$-tests reported in this work are two-sided. A block bootstrap was considered and rejected on structural grounds: resampling blocks of days removes triggering parents while retaining full exposure, which biases $K$ downward; stability is instead assessed on contiguous, disjoint sub-periods (see Robustness).

Because $K$ is constrained positive, the Wald interval on $\log K$ excludes zero by construction and cannot test the hypothesis $K = 0$; moreover, the five kernel-shape parameters are unidentified under that null, so the likelihood-ratio (LR) statistic has no $\chi^2$ reference distribution (a Davies-type boundary problem). We therefore test $K = 0$ by an LR comparison of the full model against the same model with identical covariates and the triggering term removed, giving observed statistics $2\Delta\ell = 900.3$, 245.8 and 101.3 for CONUS, South Asia and the Philippines, and calibrate the statistic by parametric bootstrap in the Philippines, the region with the weakest evidence: 79 synthetic catalogs are simulated from the fitted no-trigger model, both models are re-estimated on each replicate with all kernel-shape parameters free---so that the null distribution incorporates the maximization over parameters unidentified under the null---and the Monte Carlo $p$-value is $(1 + \#\{\mathrm{LR}_{\mathrm{null}} \ge \mathrm{LR}_{\mathrm{obs}}\})/80$, whose minimum attainable value is $1/80 = 0.0125$, an exact 5\% test. The resulting $p$-value is $p = 0.0125$, the minimum attainable with 79 replicates: the largest null statistic is 10.6, an order of magnitude below the smallest observed value.

\subsection*{Stochastic reconstruction}
As an independent check on the direct maximization, we also estimated the classic and full models of each region by stochastic reconstruction\cite{zhuang2002stochastic,zhuang2019semiparametric}, an expectation--maximization scheme on the latent branching structure\cite{veen2008estimation} that extends the stochastic declustering used above for $\mu(c)$ to every component of the model. The term refers to this whole estimator, of which declustering is one step. As in the model-independent stochastic declustering of Marsan and Lengliné\cite{marsan2008extending}, the branching probabilities are used to re-estimate the triggering kernel non-parametrically, here the temporal kernel on its 30 daily lags, while the remaining components keep their parametric form. Because the count in a cell-day is Poisson and its mean is a sum of one background term and one term per earlier event, the E-step is exact: given the count, the numbers of events attributed to the background and to each candidate parent $j$ are multinomial, with probabilities proportional to $B(c,t)$ and to $K\,\kappa(m_j)\,g(t-t_j)\,f(c_j\!\to\! c)$. The reporting factor $\nu(t)$ cancels from these probabilities, and no ordering ambiguity arises because triggering begins on the day after an event.

Given these probabilities, the expected complete-data log-likelihood separates into parts that can each be maximized directly. The temporal kernel is estimated without a parametric form: writing $h(\ell) = K g(\ell)$, we set $h(\ell) = n_\ell / E_\ell$, where $n_\ell$ is the expected number of events attributed to parents $\ell$ days earlier and $E_\ell = \sum_j \kappa(m_j)\,\nu(t_j+\ell)$ is the corresponding exposure, summed over parents whose lag-$\ell$ day falls within the training window; then $K = \sum_\ell h(\ell)$ and $g = h/K$. The exposure keeps parents near the end of the window, whose later offspring are not observed, from shortening the kernel. The productivity $\kappa$ is estimated separately for each size class, with missing sizes as a class of their own, under a Gamma prior with shape and rate 2 that prevents a class with no attributed offspring from being switched off permanently. The spatial kernel keeps its parametric form, because the reconstructed offspring (509, 194 and 64 in the CONUS, South Asia and Philippine full models) are too few to resolve a distance profile. Finally, $\mu_0$, $\boldsymbol{\beta}$ and $\boldsymbol{\gamma}$ are re-estimated jointly by maximizing a concave objective with an analytic gradient, in which $\mu_0$ and $\boldsymbol{\beta}$ are informed by the background-attributed counts and $\boldsymbol{\gamma}$ by all counts, because $\nu(t)$ multiplies both terms of Eq.~\eqref{eq:intensity}; $\mu(c)$ is then updated as in the direct estimator. These steps are repeated until both the log-likelihood and $K$ are stable.

The free temporal kernel (30 lag values constrained to unit sum, hence 29 free values, in place of the two Omori parameters) and the separate productivity of each size class add about thirty parameters to the direct specification, so the reconstruction reaches a higher likelihood than the direct maximization. Because the reconstruction iterates the update of $\mu(c)$ to convergence, we compare it with direct fits whose updates of $\mu(c)$ are also continued to their fixed point (twenty iterations in the CONUS full model, which has not settled by then). These fixed-point fits are used only for the likelihood comparison below, whereas the branching parameters and reduction factors quoted in Results and in Supplementary Table~9 refer to the three-iteration direct fits of Table~\ref{tab:ablation}. In the Philippines we also ran the reconstruction with the temporal kernel restricted to the Omori form; it then exceeds the direct fit by only 0.51 and 0.37 units of log-likelihood in the classic and full models, with $K$ within 2\%, a margin consistent with the extra freedom of the per-class productivities. Read as an approximate likelihood-ratio statistic on thirty degrees of freedom (approximate because $\mu(c)$ is a smoothed estimate rather than a maximum-likelihood one, and follows a different path in the two estimators), the gain of the free kernel is significant in the three classic models ($p < 10^{-3}$) and in the CONUS full model ($p \approx 10^{-5}$), but not in the South Asia ($p \approx 0.09$) or Philippine ($p \approx 0.56$) full models. Against the three-iteration direct fits of Table~\ref{tab:ablation}, which stop short of their fixed point, the corresponding values for the three full models are $p \approx 3\times10^{-8}$, 0.04 and 0.33. The branching parameters obtained by reconstruction are listed in Supplementary Table 9. The reconstructed temporal kernels themselves are shown in Supplementary Fig.~3: they concentrate 37--51\% of their mass at lags of 1--3 days and decay roughly as a power law, which an Omori--Utsu law fitted to the reconstructed counts reproduces better than an exponential in every region and model.

\subsection*{Model variants and comparison design}
We fit seven variants of Eq.~\eqref{eq:intensity} in each region by switching terms of the same likelihood on or off (Table~\ref{tab:ablation}). The two reference models are a homogeneous Poisson model and a static-background model whose intensity is proportional to $\mu(c)$, each with a single free parameter. Two models then extend the static background in different directions. The rain-only model adds the rainfall covariates and the calendar-year and day-of-week reporting terms, with no triggering ($K=0$, 26 parameters). Classic ETAS adds triggering and the same reporting terms to a stationary background ($\beta=0$, 20 parameters). Neither of these two models is a special case of the other. ETAS-R contains both, combining the rainfall-forced background with triggering (32 parameters). ETAS-R with terrain adds the five terrain covariates (37), and the full model adds the two media-attention indices (39). All variants are fitted with the same implementation, data and evaluation protocol, so the difference between a model and the one it extends can be attributed to the added component. With CHIRPS we fitted the models only up to ETAS-R, since the aim was to replicate the reduction in $K$ with an independent rainfall product.

\subsection*{Evaluation metrics}
All predictive metrics are computed on the held-out window (1 January 2015 to 30 September 2017) with parameters frozen at their training values. (i) Out-of-sample log-likelihood: Eq.~\eqref{eq:loglik} evaluated on test cell-days. (ii) Information gain in nats per event relative to the homogeneous Poisson reference, $(\ell_{\text{model}} - \ell_{\text{ref}})/N$, standard in earthquake-forecast evaluation\cite{kagan2000probabilistic}. We also track a spatial variant of this quantity: the information gain of the within-day spatial distribution, conditional on each day's regional event total, which removes the reporting level from the comparison. (iii) The area under the receiver operating characteristic curve (AUC) over cell-days, computed by ranks with events as positives and a random sample of $4\times10^{6}$ cell-days as controls (an unbiased estimator given tens of millions of non-events) with a fixed seed. (iv) The Molchan diagram\cite{molchan1990strategies,zechar2008testing}: alerted space--time fraction versus fraction of missed events, summarized by the area skill score $\mathrm{ASS} = 1 - 2\,\mathrm{area}$. The alerting rule is a threshold on the predicted intensity: a cell-day is under alert when $\Lambda(c,t)$ is at or above the threshold, the alerted fraction is the share of test cell-days so flagged, and the curve is traced by lowering the threshold from the largest predicted value to zero. For LHASA the same rule is applied to its continuous score, and LHASA v1's two categorical alert levels give its own operating points. We compute the diagram exactly rather than on a grid of thresholds. The fraction of missed events changes only at the intensity of a test event, so these intensities are the vertices of the curve, and between two of them the curve is flat. We integrate this staircase as it stands, so that ASS measures the area under the operating points an alerting rule can actually reach. Joining consecutive vertices by straight lines instead, which would credit randomization between two thresholds, raises ASS by 0.007--0.012 in the Philippine fits; randomizing only among cell-days tied at the same intensity raises it by less than 0.004. For a constant-intensity model there is no trade-off to integrate and ASS is undefined; such entries are shown as ``---'' in the tables. (v) Capture at equal alerted area: the fraction of test events inside the top-ranked cell-days when the model alerts exactly the comparator's alerted fraction of space--time. Operating points for the LHASA comparisons are fixed in advance: LHASA v1's moderate-or-high alert area in each region, and alerted fractions of 1, 2, 5, 10 and 20\% for LHASA v2. At each operating point the capture fractions carry 95\% Wilson intervals and are compared by a two-proportion test (Supplementary Note~7). Because the two models are scored on the same events and their hits are positively correlated, treating them as independent samples makes the test conservative. Following the diagnostics reported in the main text, monotonicity statements along the model sequence are restricted to test log-likelihood, AUC, information gain and $K$.

The AIC column of Table~\ref{tab:ablation} is an in-sample descriptive index. Its parameter count includes only the free parameters of the numerical maximization, whereas the EM-estimated, spatially smoothed field $\mu(c)$ contributes effective degrees of freedom for which no standard closed-form count exists. Because $\mu(c)$ is shared by every model except the homogeneous Poisson reference, AIC differences between those rows remain informative, but AIC understates absolute model complexity, and all model selection in this work rests on the held-out log-likelihood, information gain and AUC.

\subsection*{LHASA v1 and v2 benchmarking protocol}
\textbf{LHASA v1.} We reproduced NASA's Landslide Hazard Assessment for Situational Awareness (LHASA) v1.1.1 decision tree exactly from the original code and data\cite{kirschbaum2018satellite}: a 7-day antecedent rainfall index (ARI) with weights proportional to the inverse squared day age, computed on IMERG's native $0.1^{\circ}$ grid; a cell is wet when the ARI exceeds NASA's local ARI95 threshold raster (stored in tenths of mm); moderate alerts require wet conditions and susceptibility class $>2$, high alerts susceptibility $>4$, on the 30-arcsec global susceptibility map\cite{stanley2017heuristic}. Per model cell we record the fraction of area under moderate and high alert; the continuous comparison score is moderate $+$ high (high counted twice), and LHASA's own categorical operating points define the equal-area comparison, with ETAS-R alerting exactly the same fraction of territory (4.95\%, 9.21\% and 5.83\%). The v1 window is 1 January 2015 to 30 September 2017 (1{,}300, 734 and 131 events; Fig.~\ref{fig:skill}). \textbf{LHASA v2.} We ran NASA's original XGBoost model (300 trees)\cite{stanley2021datadriven} with its six official inputs (lithology, slope, peak ground acceleration, profile soil wetness, two-day antecedent rain, and same-day rain scaled by the local 99th percentile) on NASA's static rasters; profile wetness is SMAP L4 (SPL4SMGP.008), one reading per day as in operations. SMAP L4 soil-moisture fields are available from 31 March 2015 (launch: 31 January 2015), so this comparison window starts on 1 April 2015 and both models are evaluated on the identical window slice with the same observation indices: 1{,}177, 707 and 123 events. LHASA v2 natively runs at 30 arcsec; the probability per $0.25^{\circ}$ cell is the maximum over a fixed random sample of 25 pixels per cell, a declared approximation matching the operational question of whether the cell contains a dangerous location. 

\subsection*{Residual diagnostics and count calibration}
Goodness of fit is assessed using Ogata's transformed-time residuals \cite{ogata1988statistical}, adapted here to the daily discretization. Let $\tau(t)$ denote the cumulative intensity summed over cells. Mapping the events to transformed time should yield a unit-rate Poisson process for a correctly specified model. We test this property using Kolmogorov--Smirnov (KS) statistics applied both to the unit-exponential increments and to the uniformity of the rescaled event times (Supplementary Fig. 1), with the latter used for all quoted $p$-values. Nominal KS $p$-values are biased towards acceptance. Parameters are estimated from the same training data on which the tests are performed, introducing a Lilliefors-type effect that is strong for models with a reporting term: the score equation of each calendar-year indicator of $\nu(t)$ equates the fitted intensity integrated over that training year with the observed count, so the empirical distribution of the rescaled times is pinned at every year boundary, and a correctly specified model typically returns a nominal $p$-value close to one. In addition, same-day ties are deterministically distributed at evenly spaced fractions of the daily increment. This further favors uniformity, particularly because $\sim$44\% of events have a midnight placeholder timestamp. We therefore construct a conditional Monte Carlo reference distribution for the statistic. Holding the fitted daily intensity fixed, we redistribute the observed number of events in each training year across that year’s days with probabilities proportional to the fitted daily intensity. For the two models without a reporting term, we condition on the total count over the whole training window. Same-day ties are treated identically in the observed and simulated catalogs. With 20,000 replicates, the conditional tail probability is calculated as  
\begin{equation}   p_{\mathrm{cond}}=\frac{1+\#\{D_{\mathrm{sim}}\geq D_{\mathrm{obs}}\}}{20{,}001},
\end{equation}
whose smallest attainable value is \(5\times10^{-5}\). This procedure reproduces the annual-count constraints and the treatment of same-day ties, but it is not a full parametric bootstrap: it holds the fitted intensity fixed, does not generate new self-exciting event histories and does not refit the model to each simulated catalog. It therefore does not reproduce the complete parameter-estimation effect. We interpret \(p_{\mathrm{cond}}\) as a conditional residual-diagnostic tail probability, a weaker statement than a fully calibrated goodness-of-fit \(p\)-value. The conditional reference distribution omits the additional constraints imposed by the day-of-week indicators. Including them lowered the conditional tail probability in a check on the Philippines, so the reported values are, if anything, upper bounds relative to this conditional reference. Nominal \(p\)-values and conditional Monte Carlo tail probabilities for all models and regions are reported in Supplementary Table 2.

At the nominal level the full model would not be rejected in any region ($p=0.247$, $0.0501$ and $0.404$ for CONUS, South Asia and the Philippines), whereas classic ETAS is rejected in CONUS ($p=0.0152$) and the homogeneous Poisson model in all three regions ($p=6.39\times10^{-142}$, $1.41\times10^{-53}$, and $2.02\times10^{-10}$). Under the conditional Monte Carlo reference, every model has a tail probability below 0.01 in every region. For the full model, $p_{\mathrm{cond}}=4.5\times10^{-4}$ in CONUS, $5\times10^{-5}$ in South Asia, where no simulated statistic reached the observed one, and $5.4\times10^{-3}$ in the Philippines. Out-of-sample calibration provides a complementary check by comparing the expected and observed numbers of events in the test window under the frozen model. The model predicts 1{,}340 events in CONUS against 1{,}300 observed (ratio 1.03), 468 against 734 in South Asia (ratio 0.64), and 134 against 131 in the Philippines (ratio 1.02). The aggregate under-prediction in South Asia is consistent with post-training growth in reporting that is not captured by the frozen year effects.

\subsection*{Robustness}
Three independent checks support the robustness of our results. First, we verified that models without rainfall covariates give identical estimates in the IMERG and CHIRPS analyses, as expected. CHIRPS also reproduces the reduction in $K$, with ETAS-R giving $K=0.0814$, $0.1437$, and $0.1123$ compared with $0.1542$, $0.3334$, and $0.2196$ for classic ETAS. Second, the reduction remains stable across time in the weakest region. Refitting the Philippine record on four contiguous, non-overlapping sub-periods gives a reduction in $K$ in all four cases, by factors of $4.40$, $2.15$, $4.30$, and $3.98$ (median $4.14\times$). 
Finally, we also ran 15  consistency checks on data processing, feature construction and evaluation. All our checks pass in each of the three regions, including the expected $\mathrm{AUC}=0.5$ for a constant intensity field, near-chance performance for a shuffled field, a monotone Molchan curve within $[0,1]$, and zero triggering contribution at non-positive lags.

\subsection*{Negative-result experiments}
Full numeric tables for the three experiments below are given in Supplementary Tables~3--5.
We tested three extensions of the full model, none of which improved both likelihood and discrimination consistently across regions.
(i) \emph{Soil-moisture covariates.} Volumetric soil water in the top two layers (level and per-cell standardized anomaly), from ERA5-Land (accessed via the Open-Meteo archive interface) on the model grid, was added to the full Philippine model to test whether a soil-water state variable adds information beyond antecedent-rainfall functions of the same forcing\cite{bogaard2018invited,wicki2021simulated}: test log-likelihood changed by $-0.1$ nat and AUC by $+0.0023$ (0.8927 versus 0.8904), with $\Delta\mathrm{AIC} = -9.5$. (ii) \emph{Nonlinear rainfall response.} Selected rainfall features were expanded in hinge bases $\max(0, x - k)$ with knots at the 50th, 90th and 99th percentiles of their nonzero values, making the log-intensity response piecewise linear so it can saturate. Out-of-sample likelihood gains were $+7.5$, $+23.2$ and $+9.2$ nat, but AUC changed by only $+0.0003$ (CONUS), $+0.0003$ (South Asia) and $-0.0058$ (Philippines), and tail calibration did not improve (1.14 to 1.20; 0.61 to 0.62; 0.80 to 0.80); the linear model was retained. (iii) \emph{Rolling recalibration.} In an operational mode, a single daily scale factor was re-estimated from the observed-to-expected event ratio over the trailing 365 days with a 7-day data latency, clipped to $[0.2, 5.0]$, with all other parameters frozen. The outcome is asymmetric: recalibration degraded out-of-sample likelihood where the fixed model is already calibrated ($-4.9$ nat in CONUS and $-9.9$ nat in the Philippines, with expected-to-observed ratios 1.03 and 1.02) but improved it by $+54.5$ nat ($+0.074$ per event) in South Asia, lifting the expected-to-observed ratio from 0.64 to 1.03. AUC was left essentially unchanged in all three regions (CONUS 0.9650 versus 0.9648, South Asia 0.9694 versus 0.9692, Philippines 0.8904 versus 0.8897).

\subsection*{Data availability}
The Global Landslide Catalog is publicly distributed by NASA (Open Data portal, \url{https://data.nasa.gov}). GPM IMERG Final Run daily precipitation (GPM\_3IMERGDF\allowbreak.07) is available from the NASA Goddard Earth Sciences Data and Information Services Center (GES DISC, \url{https://disc.gsfc.nasa.gov}; Earthdata login) and was accessed via OPeNDAP. CHIRPS v2.0 daily precipitation is openly available from the Climate Hazards Center (\url{https://data.chc.ucsb.edu/products/CHIRPS-2.0/}). The Copernicus DEM GLO-90 is openly available through the AWS Open Data program (\texttt{copernicus-dem-90m}). SMAP L4 profile soil wetness (SPL4SMGP.008) is available from the NASA NSIDC DAAC via Earthdata. ERA5-Land soil-moisture series were accessed through the Open-Meteo archive interface (\url{https://open-meteo.com}); the underlying product is distributed by the Copernicus Climate Data Store. LHASA v1 threshold and susceptibility rasters and the LHASA v2 model and static inputs are distributed by NASA (\url{https://github.com/nasa/LHASA}). The sub-kilometre analysis (Supplementary Note~4) uses the GLC location-accuracy field (\texttt{location\_accuracy}) of the same catalog (\url{https://data.nasa.gov/dataset/global-landslide-catalog-export}) and Daymet V4~R1 daily precipitation on a 1-km grid\cite{daymet2022}, distributed by the ORNL DAAC through NASA Earthdata (\url{https://doi.org/10.3334/ORNLDAAC/2129}). After a free Earthdata login, the Daymet files can be retrieved through OPeNDAP from collection C2532426483-\allowbreak ORNL\_CLOUD.

\subsection*{Code availability}
The methodology builds on standard, widely documented approaches to clustered event processes, including Hawkes and ETAS models, the Omori--Utsu kernel, likelihood-based inference, and expectation--maximization. Their combination with rainfall forcing, spatial susceptibility and reporting variability is used here to address the attribution problem. The authors will be pleased to provide the complete code and supporting materials upon request.

% ======================= BACK MATTER =======================
\section*{Acknowledgements}
GP acknowledges support from the DyDéCo project and from the CPJ Chair at ENS de Lyon and CNRS.

\section*{Author contributions}
V.C., J.Z. and G.P. conceived the study. V.C. and G.P. performed the data and statistical analyses. All authors contributed to the interpretation of the results, critically evaluated the manuscript, and contributed to its writing.

\section*{Competing interests}
The authors declare no competing interests.

\bibliographystyle{unsrtnat}
\bibliography{biblio/references}

\end{document}